\documentclass{article}

\usepackage{microtype}
\usepackage{graphicx}
\usepackage{subcaption}
\usepackage{booktabs}
\usepackage{array}
\usepackage{multirow}
\usepackage{placeins}

\usepackage{hyperref}

\usepackage[preprint]{icml2026}
\hypersetup{pdfsubject={Preprint}}

\usepackage{amsmath}
\usepackage{amssymb}
\usepackage{mathtools}
\usepackage{amsthm}

\usepackage[capitalize,noabbrev]{cleveref}

\usepackage{tikz}
\usetikzlibrary{arrows.meta,positioning}
\usepackage{pgfplots}
\pgfplotsset{compat=1.17}

\definecolor{cNavy}{RGB}{24,58,99}
\definecolor{cTeal}{RGB}{15,118,110}
\definecolor{cCoral}{RGB}{194,65,12}
\definecolor{cGold}{RGB}{180,125,20}
\definecolor{cPurple}{RGB}{109,40,217}
\definecolor{cGray}{RGB}{90,98,110}
\definecolor{cLightGray}{RGB}{246,247,249}

\theoremstyle{plain}
\newtheorem{theorem}{Theorem}[section]
\newtheorem{proposition}[theorem]{Proposition}

\theoremstyle{definition}

\theoremstyle{remark}

\DeclareMathOperator{\LN}{LN}
\DeclareMathOperator{\Attn}{Attn}
\DeclareMathOperator{\FFN}{FFN}
\DeclareMathOperator{\GELU}{GELU}
\DeclareMathOperator{\softmax}{softmax}
\DeclareMathOperator{\diag}{diag}
\DeclareMathOperator{\tr}{tr}
\DeclareMathOperator{\rank}{rank}
\DeclareMathOperator{\ulp}{ulp}
\DeclareMathOperator{\relF}{relF}
\newcommand{\R}{\mathbb{R}}
\newcommand{\F}{\mathbb{F}}
\newcommand{\1}{\mathbf{1}}
\newcommand{\norm}[1]{\left\|#1\right\|}

\icmltitlerunning{FP16 Parameter Recovery}

\begin{document}

\twocolumn[
  \icmltitle{Black-Box Parameter Recovery of Multilayer Transformers in FP16: Attack on Pythia-14M}

  \icmlsetsymbol{equal}{*}

  \begin{icmlauthorlist}
    \icmlauthor{Jiaqi Zheng}{aff1}
    \icmlauthor{Shi Tang}{aff2}
    \icmlauthor{Zirui Chen}{aff1}
    \icmlauthor{Xiaoyang Dong}{aff1}
  \end{icmlauthorlist}

  \icmlaffiliation{aff1}{Tsinghua University}
  \icmlaffiliation{aff2}{Shandong University}
  \icmlcorrespondingauthor{Xiaoyang Dong}{xiaoyangdong@tsinghua.edu.cn}

  \icmlkeywords{Model Extraction, Cryptanalytic Extraction, Transformers, Finite Precision, FP16, Pythia-14M, AI Security}

  \vskip 0.3in
]

% Required by icml2026.sty to print the review/preprint/accepted notice
\printAffiliationsAndNotice{}

\begin{abstract}
We demonstrate end-to-end black-box parameter extraction
of a pretrained multilayer Transformer under native FP16
inference.
Our attack requires only continuous input embeddings and
the corresponding residual outputs before the final LayerNorm.
To overcome FP16 rounding errors, we introduce zero-carrier
and asymmetric-scale probing to isolate attention signals
and reconstruct intermediate hidden states.
We further exploit the even--odd decomposition of GELU
to recover feed-forward parameters.
Using 408,640 query sequences on Pythia-14M, we recover
the exact six-layer ordering, correctly assign all 24
attention heads, and match 94.89\% of feed-forward neurons
with both input and output cosine similarities above 0.95.
The recovered model achieves a relative residual error
of only 0.866\% on held-out random embeddings.
\end{abstract}

\section{Introduction}
\label{sec:intro}

Cryptanalytic model extraction seeks to recover the internal parameters of a neural network up to functional symmetries from black-box input--output queries~\citep{carlini2020cryptanalytic,canales2024polynomial}.
For multilayer Transformers~\citep{vaswani2017attention}, extraction is complicated by Pre-LayerNorm (Pre-LN), softmax attention, rotary position embeddings (RoPE), smooth GELU nonlinearities, and multi-layer residual coupling.
Recent breakthroughs demonstrated high-precision extraction of real pretrained Transformers: \citet{tang2026gpt2} recovered pretrained \texttt{GPT-2 small}~\citep{radford2019gpt2} ($12$ layers) from FP64 last-position logits ($7.51\times 10^8$ queries, $\approx 15\text{ h}$ on A100), while \citet{shen2026finite} achieved native 32-bit (FP32) backbone recovery of unmodified \texttt{EleutherAI/pythia-14m} ($6$ layers) from continuous embeddings to pre-Final-LN residuals ($2.13\text{M}$ sequences / $6.23\text{M}$ tokens, $262$--$266\text{ min}$ on RTX~4090).

Yet practical inference predominantly executes in 16-bit floating-point arithmetic~\citep{dao2022flashattention}.
In their finite-precision boundary study, \citet{shen2026finite} evaluated isolated module-level diagnostics under \texttt{fp16\_mixed} (\citealt{shen2026finite}, Table~14), reporting $0/24$ heads on blind attention separation and $121/3{,}072$ FFN units on their \texttt{u90} sub-test alongside separate warm-started downstream evaluations.
They highlighted sub-32-bit (FP16/BF16/FP8) multilayer recovery as Open Problem~\#4~\citep[Section~8.2]{shen2026finite}.
This motivates our central question:

\begin{quote}
\itshape
How accurately can an adversary recover the structure, directional parameters, weights, and residual function of a real pretrained multilayer Transformer backbone when online queries execute in FP16 with Flash SDPA and expose pre-Final-LN continuous residuals?
\end{quote}

\begin{table*}[t]
\caption{Context and interface comparison with prior black-box multilayer Transformer extraction studies (spanning different hardware, query distributions, interfaces, and accuracy criteria; published budgets reported for context).}
\label{tab:comparison}
\vskip 0.06in
\begin{center}
{\fontsize{8pt}{9.5pt}\selectfont
\setlength{\tabcolsep}{4pt}
\begin{tabular}{@{}
  >{\raggedright\arraybackslash}p{2.20cm}
  >{\raggedright\arraybackslash}p{2.35cm}
  >{\raggedright\arraybackslash}p{2.25cm}
  >{\raggedright\arraybackslash}p{3.45cm}
  >{\raggedright\arraybackslash}p{3.10cm}
  >{\raggedright\arraybackslash}p{2.30cm}@{}}
\toprule
\textbf{Method} & \textbf{Target Model} & \textbf{Precision \& Interface} & \textbf{Structural / Parameter Recovery} & \textbf{Output Error (Regime)} & \textbf{Seqs / Time (GPU)} \\
\midrule
\citet{lin2026multilayer} & $\le$6L Transf.\ (Synth.) & FP128; Emb.$\to$Res. & Synthetic recovery ($d\!=\!20$) & Per-instance exactness & -- \\
\citet{lin2026deep} & 8--24L Transf.\ (Synth.) & FP64; Emb.$\to$Res. & Weight max $\le 8.10\times 10^{-6}$ & Output max $\le 1.04\times 10^{-6}$ & -- \\
\citet{tang2026gpt2} & \texttt{GPT-2 small} (12L, Real) & FP64; Emb.$\to$Logit & 144/144 heads, 36,864 FFN & Med $7.1\times 10^{-7}$ (max $9.5\times 10^{-3}$)$^{\rm a}$ & 750.6M / 15\,h (A100) \\
\citet{shen2026finite} (FP32) & \texttt{Pythia-14M} (6L, Real) & FP32; Emb.$\to X_6$ & 24/24 heads, 3,072/3,072 FFN & $3.05$--$3.94\times 10^{-4}$ (\texttt{n16\_\allowbreak random})$^{\rm b}$ & 2.13M / 262--266\,m (4090) \\
\citet{shen2026finite} (FP16) & \texttt{Pythia-14M} (6L, Real) & \texttt{fp16\_\allowbreak mixed}$^{\rm c}$ & 0/24 blind head; 121 FFN \texttt{u90} & Not reported (module-level) & -- \\
\midrule
\textbf{Ours (FP16)} & \textbf{\texttt{Pythia-14M} (6L, Real)} & \textbf{FP16; Emb.$\to X_6$} & \textbf{24/24 heads (6/6 L); 2,915/3,072 FFN$^{\rm d}$} & \textbf{0.866\% relF (ref.\ 0.547\%)$^{\rm e}$} & \textbf{408.6K / 63.6\,m (5080)} \\
\bottomrule
\end{tabular}}
\end{center}
\vskip -0.02in
{\scriptsize $^{\rm a}$Last-pos logits on 204.8K real text positions (P99 $5.7\times 10^{-5}$). $^{\rm b}$All-pos $X_6$ across 2 runs ($6.23\text{M}$ tokens). $^{\rm c}$Isolated module-level diagnostics (Table~14). $^{\rm d}$Signed dual-cos $>0.95$ ($U$ $24.8\%$, $V$ $72.3\%$ relF). $^{\rm e}$All-pos $X_6$ on 512 random $T\!=\!16$ embedding sequences ($5.14\text{M}$ attack tokens; Flash SDPA).}
\vskip -0.14in
\end{table*}

Our FP16 results address one aspect of the low-precision recovery question raised by \citet{shen2026finite}, while explicitly separating four distinct notions of recovery: \emph{parameter coverage} (estimating folded coordinates across all six blocks), \emph{directional matching}, \emph{weight-magnitude error}, and \emph{held-out functional fidelity}.
The key geometric observation is that uniform radial probing ($X_0 = \eta Z$) places an $O(\eta)$ carrier on every output coordinate (at $\eta=256$, binary16 spacing is $0.25$ with round-to-nearest error up to $0.125$) while attenuating cross-layer $T_1$ signatures by $\eta^{-1}$.
We replace uniform scaling with a unified four-stage FP16 recovery pipeline (\cref{fig:overview}) resting on four contributions:

\begin{enumerate}
\item \textbf{Zero-Carrier \& Asymmetric-Scale Probing (\cref{sec:principles}).}
Sampling half-masked carriers at $R=256$ removes the $O(R)$ residual carrier on each token's quiet coordinates while parallelizing all $24$ attention heads at leading order (\cref{prop:zerocarrier}).
Holding probed target tokens at $O(1)$ scale under multi-position readout queries avoids fixed-query Key-channel rank deficiency (\cref{prop:tomo}), attaining full numerical rank $127$ of the stacked Key-scoring vector matrix across all five internal layers.

\item \textbf{Blind Attention Recovery \& Causal Ordering (\cref{sec:alg_stage1,sec:alg_stage2}).}
Showing that quadratic weight penalties create a strict blockwise local minimum at zero heads (\cref{prop:collapse}), we combine unregularized ($\mu=0$) uniform-linear lifting, normalized ridge Lie-group inversion, and blind split-head repair to recover all $24/24$ unordered heads from random initialization, followed by $64$-dim observable-subspace MILP clustering and $m=7$ null-space knock-in ordering ($6/6$ layers, $24/24$ heads assigned globally).

\item \textbf{Decoupled Six-Layer GELU Extraction (\cref{sec:alg_stage3,sec:alg_stage4}).}
Asymmetric tomography ($1.28\%$--$4.87\%$ per-layer median direction error) and covariance-whitened peeling initialize all six FFN layers; even--odd GELU lifting ($\GELU(t)=\frac{t}{2}+\psi(t)$ with exact bias translation), $16{,}129\times 512$ centered Hadamard--Gram sign decoding (flipping $116$ of $2{,}689$ strong unsigned matches: $112$ corrected, $4$ degraded), and regularized joint refinement bring signed dual-cosine ($>0.95$) recovery from $1{,}234$ to $2{,}915/3{,}072$ ($94.89\%$, retaining all $1{,}234$ Stage-3 teacher identities by Stage~4c and losing $0$ in final joint refinement).

\item \textbf{End-to-End Empirical Evaluation and Transparent Error Breakdown (\cref{sec:experiments}).}
In a single end-to-end run on \texttt{EleutherAI/pythia-14m} using $408{,}640$ attack sequences ($5.14\text{M}$ tokens, $63.6\text{ min}$ solve time on one RTX~5080, $2.88\text{ GiB}$ peak RAM, $4{,}463\text{ MiB} \approx 4.36\text{ GiB}$ sampled VRAM), our pipeline recovers exact $6/6$ layer order, $24/24$ head assignments (median OV relF $1.375\%$, min zero-lag QK cosine $0.99849$), $2{,}915/3{,}072$ signed FFN directions, and $0.866\%$ held-out residual relF on $512$ random length-$16$ sequences (vs.\ $0.547\%$ true-weight forward discrepancy).
We also report substantial remaining magnitude and bias errors ($U$: $24.83\%$, $V$: $72.28\%$, $b$: $60.46\%$, augmented QK up to $90.62\%$) directly in the main text (\cref{tab:perlayer}).
\end{enumerate}

\paragraph{Related Work.}
Cryptanalytic extraction progressed from early cloning~\citep{tramer2016stealing,jagielski2020high,rolnick2020reverse} and differential ReLU extraction~\citep{carlini2020cryptanalytic,canales2024polynomial} to smooth activations~\citep{asselineau2026nonlinear}, GLU blocks~\citep{shi2026glu}, Mixture-of-Experts~\citep{zhang2026moe}, and LLM projection heads~\citep{carlini2024stealing}.
Attention extraction spans theoretical query learning~\citep{chen2025stoc,bhattamishra2026attention,kim2026attention}, isolated softmax layers~\citep{wang2026attention}, high-precision synthetic stacks~\citep{lin2026multilayer,lin2026deep}, and FP64 extraction of \texttt{GPT-2 small}~\citep{tang2026gpt2}.
Finite-precision extraction was analyzed by \citet{xu2026finite}, demonstrated on one Transformer block by \citet{zheng2026single}, and scaled to real 6-layer \texttt{Pythia-14M} in native FP32 by \citet{shen2026finite}.

\section{Preliminaries and Threat Model}
\label{sec:preliminaries}

\subsection{Parallel-Residual Transformer Formulation}
\label{sec:arch}
We target the parallel-residual \texttt{GPT-NeoX} / \texttt{Pythia} architecture~\citep{black2022gptneox,biderman2023pythia}, specifically the unmodified pretrained \texttt{EleutherAI/\allowbreak pythia-14m} checkpoint ($L=6$ layers, model dimension $d=128$, $H_\ell=4$ heads/layer for $H=24$ total heads, head width $r=32$, FFN width $m_\ell=512$ for $m=3{,}072$ total neurons, LayerNorm $\varepsilon=10^{-5}$).
Given an input embedding sequence $X_0 = [x_{0,1},\dots,x_{0,T}]^\top \in \R^{T\times d}$, define the centering projector $P = I_d - \frac{1}{d}\1\1^\top$ (rank $p = d-1 = 127$) and the shared centered RMS normalization
\begin{equation}
\label{eq:preln}
z(x) \triangleq \frac{Px}{\sqrt{\frac{1}{d}\norm{Px}_2^2 + \varepsilon}},
\qquad
\LN_\ell^{a}(x) = \gamma_\ell^{a} \odot z(x) + \beta_\ell^{a},
\end{equation}
where $a \in \{A, F\}$ indexes the \emph{two separate} Pre-LayerNorm~\citep{ba2016layernorm} affine modules of \texttt{GPT-NeoX} (\texttt{input\_\allowbreak layernorm} for Attention and \texttt{post\_\allowbreak attention\_\allowbreak layernorm} for FFN).
Each layer $\ell \in \{0,\dots,L-1\}$ shares only $z(x_{\ell,t})$ and updates the residual stream via
\begin{equation}
\label{eq:parallel_res}
X_{\ell+1} = X_\ell + \Attn_\ell\big(\LN_\ell^{A}(X_\ell)\big) + \FFN_\ell\big(\LN_\ell^{F}(X_\ell)\big).
\end{equation}

\paragraph{Partial-RoPE Causal Self-Attention.}
Each head $h \in \{1,\dots,H_\ell\}$ at layer $\ell$ maps $\tilde{x}_t^A = \LN_\ell^A(x_{\ell,t})$ to queries, keys, and values $(q_{h,t}, k_{h,t}, v_{h,t}) \in \R^r$ with bias vectors, applies $25\%$ partial \texttt{rotate\_half} RoPE~\citep{su2024roformer} to the first $r_{\rm rot}=8$ coordinates ($B=4$ complex 2D frequency pairs with angular rates $\Theta = (1, 10^{-1}, 10^{-2}, 10^{-3})$, leaving $r_{\rm stat}=24$ static coordinates unrotated), and computes causal scaled dot-product attention:
\begin{equation}
\label{eq:attn}
\Attn_\ell(\tilde{X}^A)_t = b_{\ell}^{\rm O} + \sum_{h=1}^{H_\ell} O_{\ell,h} \sum_{i=1}^t p_{\ell,h,ti}\, v_{\ell,h,i},
\end{equation}
where $p_{\ell,h,t\cdot} = \softmax\big((s_{\ell,h,t1},\dots,s_{\ell,h,tt})\big)$ and, writing $R_j$ for the block-diagonal rotary matrix at position $j$ (positive-angle convention), the attention score at lag $\Delta = t-i \ge 0$ uses the relative rotation $\mathcal{R}(\Delta) \triangleq R_t^\top R_i$ (angle $(i-t)\theta_b$ on each rotary pair):
\begin{equation}
\label{eq:qk_score}
s_{\ell,h,ti} = \frac{1}{\sqrt{r}} q_{\ell,h,t}^\top \mathcal{R}(\Delta) k_{\ell,h,i}.
\end{equation}

\paragraph{Exact-GELU Feed-Forward Network.}
The parallel FFN sublayer acts on $\tilde{x}^F = \LN_\ell^F(x)$ using the exact Gaussian Error Linear Unit~\citep{hendrycks2016gelu}, $\sigma(u) = \GELU(u) = \frac{u}{2}\big(1+\operatorname{erf}(u/\sqrt{2})\big)$:
\begin{equation}
\label{eq:ffn}
\begin{aligned}
\FFN_\ell(\tilde{x}^F) &= \FFN_\ell^{0}(\tilde{x}^F) + b_{\ell}^{\rm out}, \\
\FFN_\ell^{0}(\tilde{x}^F) &\triangleq W_{\ell}^{\rm out}\,\sigma\!\big(W_{\ell}^{\rm in}\tilde{x}^F + b_{\ell}^{\rm in}\big).
\end{aligned}
\end{equation}

\subsection{Folded Representation and Parameter Accounting}
\label{sec:gauge}
Because $\LN_\ell^A$ and $\LN_\ell^F$ are immediately followed by linear maps, their affine parameters $(\gamma_\ell^A,\beta_\ell^A)$ and $(\gamma_\ell^F,\beta_\ell^F)$ fold losslessly into the downstream Attention and FFN projections in exact real arithmetic, so both sublayers operate directly on the shared centered direction
\begin{equation}
\label{eq:norm_dir}
z_{\ell,t} \triangleq z(x_{\ell,t}) = \frac{Px_{\ell,t}}{\sqrt{\frac{1}{d}\norm{Px_{\ell,t}}_2^2 + \varepsilon}} \in \operatorname{im}(P).
\end{equation}

\begin{proposition}[Folded Real-Arithmetic Equivalence]
\label{prop:gauge}
For the dual-LN parallel-residual Transformer~\eqref{eq:preln}--\eqref{eq:ffn}, the exact real-arithmetic map $X_0 \mapsto X_L$ is determined at each layer $\ell \in \{0,\dots,L-1\}$ by the folded Attention and FFN representations acting on $z_{\ell,t}$:
\begin{enumerate}
\item \textbf{Attention heads ($h=1,\dots,H_\ell$):} folding $(\gamma_\ell^A, \beta_\ell^A)$ gives the value-output matrix $M_{\ell,h} = O_{\ell,h} V_{\ell,h} \diag(\gamma_\ell^A) P \in \R^{d\times d}$ ($\rank \le r$, $M_{\ell,h}\1 = 0$), the augmented static bilinear kernel $K^{\rm stat}_{\ell,h} \in \R^{(d+1)\times(d+1)}$ ($\rank \le r_{\rm stat}$), and the $B=4$ rotary complex kernel pairs $(K^{{\rm re},b}_{\ell,h}, K^{{\rm im},b}_{\ell,h})$ (each $\rank \le 2$), up to head permutation $S_{H_\ell}$, query-only key-constant shifts (softmax invariance), and within-head factorizations ($\mathrm{GL}(r)$ on $O_h V_h$, $\mathrm{GL}(r_{\rm stat})$ on static $Q_h,K_h$, and matched inverse scaling plus rotation on each 2D rotary block).
\item \textbf{Feed-forward network and merged constant:} folding $(\gamma_\ell^F, \beta_\ell^F)$ gives the centered neuron rows $u_{\ell,j} = P\diag(\gamma_\ell^F)(W_\ell^{\rm in})_{j,:}^\top$, effective biases $\tilde{b}_{\ell,j}$, output columns $v_{\ell,j} = (W_\ell^{\rm out})_{:,j}$, and the merged layer constant $c_\ell = b_\ell^{\rm O} + b_\ell^{\rm out} + \sum_h O_{\ell,h} \tilde{b}^V_{\ell,h}$, up to neuron permutation $S_{m_\ell}$.
\end{enumerate}
\end{proposition}

\noindent The derivation and exact parameter budget appear in \cref{app:proof_gauge}.
For \texttt{EleutherAI/pythia-14m}, the six-layer backbone contains $1{,}189{,}632$ raw scalars ($198{,}272$/layer including both LayerNorms: $512$ LN $+ 49{,}536$ QKV $+ 16{,}512$ $O$ $+ 66{,}048$ $W^{\rm in}$ $+ 65{,}664$ $W^{\rm out}$).
Our folded student stores $n_{\rm stored} = 394{,}176 + 787{,}195 = 1{,}181{,}371$ coordinates ($n_{\rm centered} = n_{\rm stored} - 6\times 384 = 1{,}179{,}067$ centered factor coordinates after removing one $\1$-parallel direction per $Q/K/V$ row, matching the coordinate budget of \citealt{shen2026finite}).
We emphasize that $n_{\rm centered}$ is a centered factor coordinate count rather than a proven quotient-manifold dimension: continuous within-head basis symmetries ($\mathrm{GL}(32)$, $\mathrm{GL}(24)$, and $(\mathbb{C}^\times)^4$, totaling $1{,}608$ real dimensions per head or $38{,}592$ across $24$ full-rank heads) still act inside this factorized space without changing $X_0 \mapsto X_L$.
In offline FP64 single-token verification comparing the raw two-LN equations against our folded equations across the five intermediate normalized states, relative discrepancy is $5.66\times 10^{-16}$.
Furthermore, only $\1$-parallel shifts $a_\ell \1$ added to $c_\ell$ pass transparently through downstream Pre-LN to accumulate as $(\sum_\ell a_\ell)\1$ at $X_6$ (general vector shifts alter downstream normalization); hence final residual readouts alone cannot separately identify the six individual $\1$-parallel bias components.

\subsection{Threat Model and Online/Offline Isolation}
\label{sec:threat}
We adopt the continuous embedding-to-residual backbone interface of \citet{shen2026finite}, lowering the online target from FP32 to FP16:
\begin{itemize}
\item \textbf{Oracle Interface:} The estimator knows the public architecture parameters ($L,\allowbreak d,\allowbreak H_\ell,\allowbreak r,\allowbreak r_{\rm rot},\allowbreak \Theta,\allowbreak m_\ell,\allowbreak \varepsilon$) and queries unmodified \texttt{GPTNeoXModel.\allowbreak half()} in \texttt{eval} mode with FP16 \texttt{inputs\_\allowbreak embeds} $X_0 \in \F_{16}^{T\times d}$, Flash SDPA~\citep{dao2022flashattention}, \texttt{use\_\allowbreak cache=False}, TF32 disabled, and FP16 reduced-precision reductions disabled, observing the FP16 pre-Final-LN residual tensor $X_6 \in \F_{16}^{T\times d}$ at every position. (Disabling reduced-precision reductions does not exclude higher-precision internal GEMM accumulation inside CUDA kernels.)
\item \textbf{Online/Offline Isolation:} During fitting, the extractor receives only FP16 oracle responses and has zero access to target weights, internal activations, or held-out evaluation sequences; offline optimization executes in FP32/FP64 without issuing queries to any higher-precision deployment. Ground-truth weights and fresh held-out sequences are accessed only offline after freezing all recovered parameters to disk.
\end{itemize}
Embedding-table, Final-LN, and LM-head recovery are outside our target scope~\citep[cf.][]{carlini2024stealing}; we discuss the boundary with discrete text-only APIs in \cref{sec:limitations}.

\section{Geometric Principles for FP16 Probing}
\label{sec:principles}

% Figure 1: Zero-Carrier Asymmetric Principle & Unified Four-Stage 16-Bit Extraction Pipeline
\begin{figure*}[t]
\centering
\resizebox{\textwidth}{!}{%
\begin{tikzpicture}[
  font=\footnotesize,
  >=Stealth,
  stagebox/.style={
    draw=#1!80!black,
    fill=white,
    rounded corners=3pt,
    line width=0.8pt,
    align=left,
    inner sep=4pt,
    text width=2.95cm,
    minimum height=3.15cm
  }
]

% ==================== TOP ROW: PANEL (a) ====================
\node[font=\footnotesize\bfseries, anchor=west] at (0, 0.28)
  {(a) Why Uniform-Scale Probing Collapses in Native FP16 vs.\ Zero-Carrier Half-Mask Quiet Window};

% --- Left box: Prior uniform-scale failure ---
\draw[draw=cCoral!75!black, fill=cCoral!5, rounded corners=3pt, line width=0.75pt]
  (0, 0) rectangle (8.25, -2.98);
\node[font=\scriptsize\bfseries, text=cCoral!85!black, anchor=north west] at (0.15, -0.10)
  {Prior Uniform Radial Probing ($X = \eta Z$, all $d$ coords)};

% Uniform carrier bar schematic
\begin{scope}[shift={(0.55, -1.28)}, x=0.55cm, y=0.33cm]
  \foreach \i in {0,...,5} {
    \fill[cCoral!35, draw=cCoral!80!black, line width=0.4pt] (\i*0.60, 0) rectangle ++(0.42, 1.32);
  }
  \node[font=\tiny, text=cCoral!90!black] at (1.71, 1.78) {Input $\eta Z \sim 256$ (all $d$)};
  \draw[->, line width=0.75pt, cCoral!85!black] (4.25, 0.66) -- (5.85, 0.66);
  \foreach \i in {0,...,5} {
    \fill[cCoral!16, draw=cCoral!60, line width=0.35pt] (6.65+\i*0.60, 0) rectangle ++(0.42, 1.32);
    \fill[cCoral!85!black] (6.65+\i*0.60, 1.18) rectangle ++(0.42, 0.14);
  }
  \node[font=\tiny, text=cCoral!90!black] at (8.36, 1.78) {FP16 ULP $= 0.25$ on $[256, 512)$};
\end{scope}

\node[font=\scriptsize, text width=7.92cm, align=left, anchor=north west] at (0.15, -1.48)
  {$\bullet$ Subtracting $O(\eta)$ carrier leaves up to $0.125$ err; $O(\eta^{-1})$ shrinks.\\[2pt]
   $\bullet$ Module-level \texttt{fp16\_mixed}: \textbf{0/24} head sep., \textbf{121} FFN \citep{shen2026finite}.};

% --- Right box: Our Zero-Carrier Asymmetric Principle ---
\draw[draw=cTeal!75!black, fill=cTeal!5, rounded corners=3pt, line width=0.75pt]
  (8.55, 0) rectangle (16.95, -2.98);
\node[font=\scriptsize\bfseries, text=cTeal!85!black, anchor=north west] at (8.70, -0.10)
  {Ours: Zero-Carrier Half-Mask ($R=256$) + $O(1)$ Target};

\begin{scope}[shift={(8.92, -1.28)}, x=0.55cm, y=0.33cm]
  \foreach \i in {0,...,2} {
    \fill[cNavy!48, draw=cNavy!90!black, line width=0.4pt] (\i*0.58, 0) rectangle ++(0.40, 1.32);
  }
  \foreach \i in {0,...,2} {
    \fill[cTeal!15, draw=cTeal!80!black, dashed, line width=0.4pt] (2.35+\i*0.58, 0) rectangle ++(0.40, 0.14);
  }
  \node[font=\tiny, text=cNavy] at (0.78, 1.78) {Active $M$};
  \node[font=\tiny, text=cTeal!85!black] at (3.15, 1.78) {Zeroed $\bar{M}$};
  \draw[->, line width=0.75pt, cTeal!85!black] (4.48, 0.66) -- (5.75, 0.66);
  \foreach \i in {0,...,2} {
    \fill[cGray!22, draw=cGray!70, line width=0.35pt] (6.30+\i*0.58, 0) rectangle ++(0.40, 1.32);
  }
  \foreach \i in {0,...,2} {
    \fill[cTeal!70, draw=cTeal!90!black, line width=0.4pt] (8.65+\i*0.58, 0) rectangle ++(0.40, 0.72);
  }
  \node[font=\tiny, text=cGray] at (7.08, 1.78) {Discard $M$};
  \node[font=\tiny\bfseries, text=cTeal!85!black] at (10.50, 1.78) {Read $\bar{M}$ (0 carrier)};
\end{scope}

\node[font=\scriptsize, text width=8.10cm, align=left, anchor=north west] at (8.70, -1.48)
  {$\bullet$ Active half $M_t$ anchors Pre-LN ($R=256$); $\bar{M}_t$ has $256\times$ finer ULP at $1$.\\[2pt]
   $\bullet$ Stage 1: parallel sum $\sum_h \Delta\Psi_h$. Stages 2--3: target $x_0$ stays $O(1)$.};

% ==================== BOTTOM ROW: PANEL (b) ====================
\node[font=\footnotesize\bfseries, anchor=west] at (0, -3.34)
  {(b) Unified Four-Stage Recovery Pipeline on FP16 \texttt{Pythia-14M} (1,181,371 Stored Folded Coordinates)};

% Online Oracle Box on left (same height 3.15cm as Stage 1-4 boxes)
\node[draw=cCoral!80!black, fill=cCoral!5, rounded corners=3pt, line width=0.85pt,
      text width=2.48cm, minimum height=3.15cm, align=left, inner sep=4pt, anchor=north west]
      (oracle) at (0, -3.58) {
  \mbox{\scriptsize\bfseries\color{cCoral!85!black} Online FP16 Oracle}\\[4pt]
  {\tiny $\bullet$ \texttt{Pythia-14M} (\texttt{fp16})\\
  $\bullet$ Flash SDPA; 0 NaN/Inf\\
  $\bullet$ \texttt{inputs\_embeds} $\to X_6$\\
  $\bullet$ FP16 weights \& I/O\\
  $\bullet$ \textbf{408.6K} seqs / \textbf{5.14M} tok\\
  $\bullet$ Online/offline split}
};

% Four Stage Boxes (uniform minimum height 3.15cm, concise 1-line bullets)
\node[stagebox=cNavy, anchor=north west] (s1) at (3.44, -3.58) {
  \colorbox{cNavy!12}{\makebox[2.83cm][l]{\scriptsize\bfseries\color{cNavy!90!black} Stage 1: Blind Attn}}\\[4pt]
  {\tiny $\bullet$ Pure-random 24 heads ($\mu=0$)\\
  $\bullet$ Uniform lift $B_{\rm lin}=\sum M_h$\\
  $\bullet$ Lie-group $(s_h, s_h^{-1})$ inverse\\
  $\bullet$ Blind split merge \& repair\\[3pt]
  \color{cNavy!90!black}\textbf{Out: 24/24 heads (OV 1.33\%)}}
};

\node[stagebox=cTeal, anchor=north west, right=0.18cm of s1] (s2) {
  \colorbox{cTeal!12}{\makebox[2.83cm][l]{\scriptsize\bfseries\color{cTeal!90!black} Stage 2: Order}}\\[4pt]
  {\tiny $\bullet$ 64-dim observable $[K_h;V_h]$\\
  $\bullet$ Exact MILP $6\times 4$ (10,626)\\
  $\bullet$ $m=7$ null-space knock-in\\
  $\bullet$ Unconstrained 720-perm\\[3pt]
  \color{cTeal!90!black}\textbf{Out: 6/6 layers, 24/24 heads}}
};

\node[stagebox=cPurple, anchor=north west, right=0.18cm of s2] (s3) {
  \colorbox{cPurple!12}{\makebox[2.83cm][l]{\scriptsize\bfseries\color{cPurple!90!black} Stage 3: Tomo+Peel}}\\[4pt]
  {\tiny $\bullet$ Key-score matrix rank $127$\\
  $\bullet$ Proxy $\kappa\approx 240$ ($64$ seq/tgt)\\
  $\bullet$ 630-dim tangent GLS-LM\\
  $\bullet$ Cov.-whitened peel + mean\\[3pt]
  \color{cPurple!90!black}\textbf{Out: $z_1\dots z_5$ (1.3--4.9\%)}}
};

\node[stagebox=cGold, anchor=north west, right=0.18cm of s3] (s4) {
  \colorbox{cGold!14}{\makebox[2.83cm][l]{\scriptsize\bfseries\color{cGold!85!black} Stage 4: Even+Joint}}\\[4pt]
  {\tiny $\bullet$ GELU $\sigma(t)=\frac{t}{2}+\psi(t)$ lift\\
  $\bullet$ $16{,}129\times 512$ sign dec.\\
  $\bullet$ Std.\ GELU + joint anchor\\
  $\bullet$ Offline eval post-freeze\\[3pt]
  \color{cGold!85!black}\textbf{Out: 2,915/3,072, 0.866\%}}
};

% Dashed black-box boundary centered in corridor (x=3.10), arrows clear of rotated label
\draw[dashed, line width=0.8pt, cGray] (3.10, -3.52) -- (3.10, -6.78);
\node[font=\tiny\bfseries, cGray, rotate=90, anchor=center, fill=white, inner sep=1.5pt]
  at (3.10, -5.15) {Black-Box Boundary};
\draw[->, line width=0.75pt, cCoral!85!black] (2.78, -3.84) -- (3.42, -3.84);
\draw[<-, line width=0.75pt, cNavy!85!black] (2.78, -6.46) -- (3.42, -6.46);

% Arrows between stages
\draw[->, line width=0.8pt, cNavy] (s1.east) -- (s2.west);
\draw[->, line width=0.8pt, cTeal] (s2.east) -- (s3.west);
\draw[->, line width=0.8pt, cPurple] (s3.east) -- (s4.west);

% Bottom summary strip strictly BELOW Stage 1-4 boxes (relative anchor -> zero overlap!)
\node[draw=cNavy!40, fill=cLightGray, rounded corners=2pt, line width=0.5pt,
      font=\tiny, text width=13.30cm, align=center, inner sep=3pt,
      anchor=north west] at ([yshift=-0.22cm]s1.south west) {
  \textbf{Offline Extractor (FP32/FP64, zero target weights during fitting):} Single RTX 5080, \textbf{63.6 min} solve (63.9 min total), 2.88 GiB RAM, 4.36 GiB (4,463 MiB) sampled VRAM.
};

\end{tikzpicture}%
}
\caption{Overview of the zero-carrier asymmetric-scale FP16 recovery framework. (a) Uniform radial probing places an $O(\eta)$ carrier on all coordinates, incurring binary16 spacing $0.25$ (round-to-nearest error up to $0.125$) on $[256,512)$ while shrinking $O(\eta^{-1})$ cross-layer terms; half-masking per token creates a carrier-free quiet window ($256\times$ finer ULP at magnitude $1$) while keeping probed targets $x_0$ at $O(1)$ scale in asymmetric tomography. (b) Unified four-stage approximate backbone recovery pipeline querying an FP16 Flash-SDPA oracle with offline FP32/FP64 fitting and post-freeze evaluation.}
\label{fig:overview}
\end{figure*}
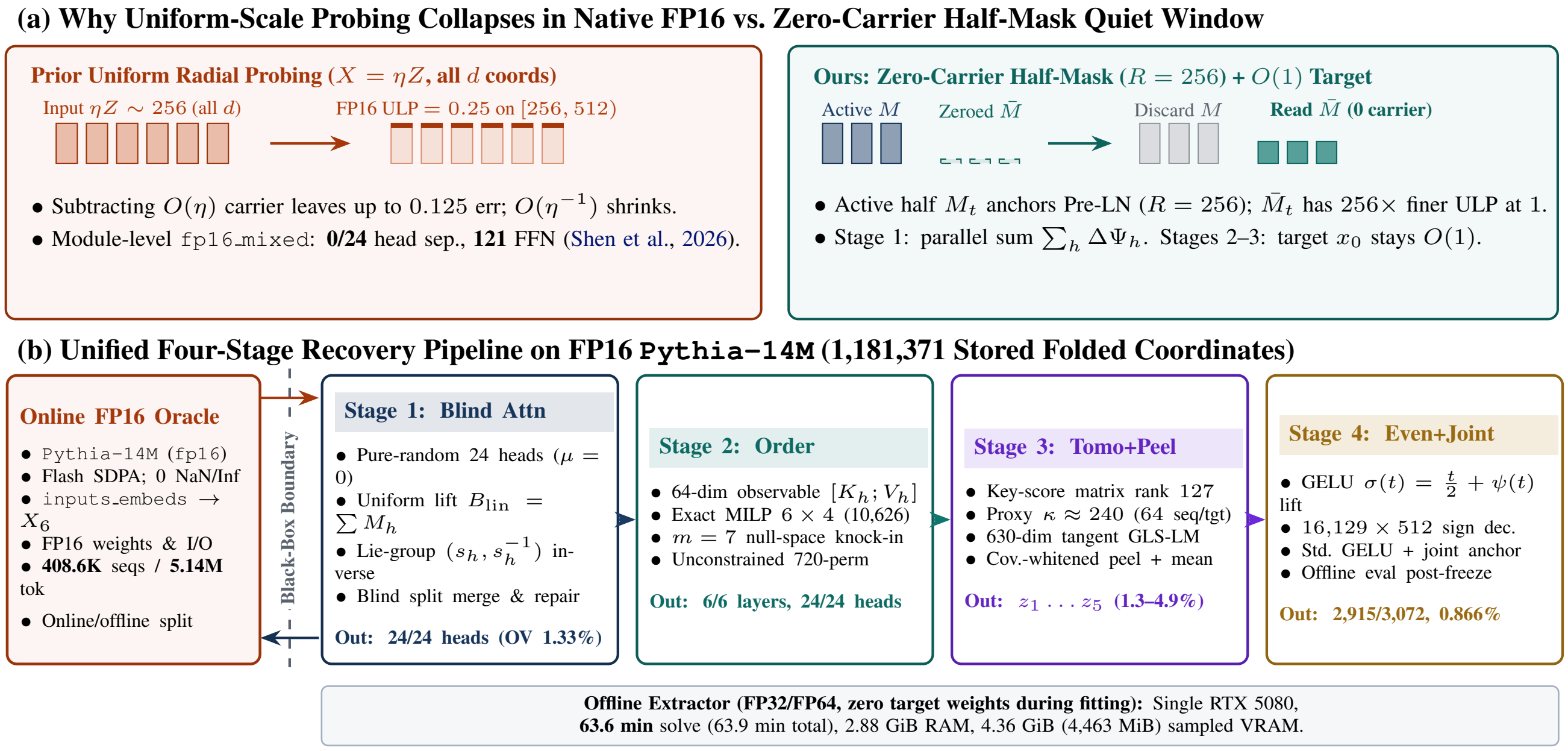

\subsection{Why Uniform Radial Probing Degrades in FP16}
\label{sec:fp16_collapse}
Prior multilayer extraction methods~\citep{lin2026multilayer,lin2026deep,shen2026finite} decouple depth by feeding uniformly scaled inputs $X_0 = \eta Z$ with $\eta \gg 1$.
In exact real arithmetic, because Pre-LN is asymptotically scale-invariant and each sublayer adds an $O(1)$ increment to an $O(\eta)$ residual stream, expanding $X_L(\eta Z)$ gives
\begin{equation}
\label{eq:radial_exp}
X_L(\eta Z) = \eta Z + T_0(Z) + \eta^{-1} T_1(Z) + O(\eta^{-2}),
\end{equation}
where $T_0$ aggregates zeroth-order parallel outputs and $T_1$ encodes first-order cross-layer derivatives.

In IEEE~754 binary16~\citep{ieee2019fp}, normal numbers carry $10$ explicit fraction bits ($11$ bits of significand precision), with spacing $\ulp(x) = 2^{\lfloor \log_2 |x|\rfloor - 10}$ on the nonzero normal range (subnormal spacing is constant $2^{-24}$) and maximum finite value $65{,}504$.
Separating real asymptotic behavior from finite-precision rounding reveals two compounding difficulties for uniform scaling (\cref{fig:overview}a, left):
\begin{enumerate}
\item \textbf{Large carrier quantization on $T_0$:} For coordinates in $[256, 512)$, binary16 spacing is $0.25$ and round-to-nearest error is bounded by $0.125$. Subtracting the known carrier $\eta Z$ leaves substantial quantization noise directly on top of $O(1)$ attention responses (consistent with the $0/24$ blind head-separation failure under \texttt{fp16\_mixed} in \citealt{shen2026finite}, Table~14).
\item \textbf{Severe $T_1$ sensitivity:} Estimating $\eta^{-1} T_1(Z)$ via multi-scale differencing and linear inversion amplifies output rounding error $\rho$ as $O(\eta\rho/\sigma_{\min})$---or $O(u\eta^2/\sigma_{\min})$ when carrier absolute rounding scales as $O(u\eta)$ for unit roundoff $u$---making cross-layer separation highly sensitive to ill-conditioned singular values $\sigma_{\min}$ in FP16.
\end{enumerate}

\subsection{Principle I: Zero-Carrier Half-Mask Readout}
\label{sec:zerocarrier}
To avoid carrying a large $O(R)$ input component on the measured coordinates while preserving leading-order depth parallelization, we decouple carrier coordinates from readout coordinates per token.
Specifically, we fix four complementary half-mask patterns ($|M_a|=|\bar{M}_a|=d/2=64$).
Each token $t$ independently draws one support $M_t$ from these four masks; its carrier vector $u_t$ is sampled as a masked Gaussian on $M_t$, normalized to unit RMS across $d$ coordinates, and quantized to FP16 \emph{without} mean subtraction.
Let $E_t \in \R^{64\times 128}$ be the coordinate-selection matrix restricting to token $t$'s quiet window $\bar{M}_t$, and define token $t$'s actual centered normalized direction
\[
w_t \triangleq \frac{\sqrt{d}\,Pu_t}{\norm{Pu_t}_2} \in \operatorname{im}(P).
\]

\begin{proposition}[Zero-Carrier Leading-Order Parallelization]
\label{prop:zerocarrier}
Fix $(L,d,T)$ and bounded backbone weights, and let $X_0 = R U \in \R^{T\times d}$ satisfy $\operatorname{supp}(u_t) \subseteq M_t$ and $\inf_t \norm{Pu_t}_2 > 0$.
In exact real arithmetic as $R \to \infty$, the quiet-window readout satisfies:
\begin{enumerate}
\item \textbf{Zero residual carrier:} $E_t (X_0)_t = 0$, so the readout coordinates of $X_L(RU)_t$ have magnitude $O(1)$ rather than $O(R)$ (e.g., binary16 spacing shrinks by $256\times$ between magnitude $256$, $\ulp(256)=0.25$, and magnitude $1$, $\ulp(1)=2^{-10}\approx 9.8\times 10^{-4}$).
\item \textbf{Leading-order parallelization:} Every layer $\ell \in \{0,\dots,L-1\}$ receives the same leading normalized direction $z_{\ell,t} = w_t + O(R^{-1})$.
\item \textbf{Leading-order attention isolation:} Subtracting the single-token self-response $E_t X_L(Ru_t)$ cancels all direct FFN outputs, all merged layer constants $c_\ell$, and all explicit self-value terms at leading order $O(1)$ (while self-logits remain in the softmax denominator and context-dependent FFN coupling remains in $O(R^{-1})$), leaving:
\begin{equation}
\label{eq:parallel_attn_law}
\begin{aligned}
\Delta Y_t &\triangleq E_t\big(X_L(RU)_t - X_L(Ru_t)\big) \\
&= E_t \sum_{h=1}^{H} M_h \sum_{i<t} p_{h,ti}(w)\,(w_i - w_t) \\
&\quad + O(R^{-1}).
\end{aligned}
\end{equation}
\end{enumerate}
\end{proposition}

\noindent The proof appears in \cref{app:proof_zerocarrier}.
Independent per-token sampling across the four mixed half-masks couples all coordinate blocks across token pairs $(i,t)$ (avoiding the block-blindness that arises if every token in a sequence shares one fixed mask; see \cref{app:proof_zerocarrier}).
At $R=256 \ll 65{,}504$, all $63{,}200$ monitored tensors across our $409{,}152$ queries produced $0$ NaN and $0$ Inf values; in a separate synthetic observation-law check, exact zeroth-order agreement reached $1.096\times 10^{-15}$ and finite-$R$ ($R=256$) truncation error remained $0.189\%$--$0.213\%$ across $T \in \{16,64,512\}$.

\subsection{Principle II: Asymmetric-Scale Multi-Position Tomography}
\label{sec:asymmetric}
Zero-carrier probing isolates the $24$ attention heads at $O(1)$ readout magnitude, but freezes $z_{\ell,t} = w_t + O(R^{-1})$ across layers.
To observe the nonlinear internal trajectory $(z_1,\dots,z_5)$ generated by the FFN layers without $O(\eta^{-1})$ attenuation, we use \emph{asymmetric-scale probing} (\cref{fig:overview}a, right): place the probed token $x_0 \in \R^d$ at \textbf{normal $O(1)$ scale} in position $0$, followed by $T-1$ half-masked carrier tokens $R u_1,\dots,R u_{T-1}$ ($R=256$, $T=16$) in positions $1,\dots,T-1$.

By causal masking, position $0$ never attends to the large carriers and evolves through the unmodified network at $O(1)$ scale, producing true intermediate centered states $z_\ell = z(x_{\ell,0})$ ($\ell=1,\dots,5$, with $z_0 = z(x_0)$ known).
Under positive $\varepsilon$, $\norm{z_\ell}_2^2 = d\norm{Px_{\ell,0}}_2^2/(\norm{Px_{\ell,0}}_2^2+d\varepsilon) < d$, so $z_\ell$ lies strictly inside the centered open ball of radius $\sqrt{d}$; approximating $z_\ell$ on the sphere of radius $\sqrt{d}$ neglects the $d\varepsilon/r_\ell^2$ term (with Euclidean radius $r_\ell = \norm{Px_{\ell,0}}_2$) and leaves $635$ ambient centered coordinates ($630$ spherical tangent coordinates in retraction-based GLS-LM), identifying directions rather than the five radii directly.

Let $G_{t,h}(z_\ell) = E_t\big[p_{t,h}(z_\ell)(M_h z_\ell - a_{t,h})\big] \in \R^{64}$, where $a_{t,h}$ is the renormalized carrier value mean excluding position $0$, $p_{t,h}(z_\ell) = \operatorname{sigmoid}(k_{t,h}^\top z_\ell - \lambda_{t,h})$ with $\lambda_{t,h} = \log\sum_{i\ge 1} e^{s_{h,ti}} - \gamma_{t,h}$, $k_{t,h}$ incorporates folded query bias, RoPE, and $1/\sqrt{r}$, and $G_{\ell,t} = \sum_{h\in\mathcal{H}_\ell} G_{t,h}$.
Differencing against a reference sequence whose position $0$ holds a known large-scale anchor with direction $w_{\rm ref}$ yields the raw observation $D_t^{\rm raw} = \sum_{\ell=0}^5 [G_{\ell,t}(z_\ell) - G_{\ell,t}(w_{\rm ref})] + O(R^{-1})$.
Adding back the known reference and layer-$0$ terms gives the corrected tomography equation
\begin{equation}
\label{eq:tomo_obs}
\begin{aligned}
\Delta Y_t^{\rm corr} &\triangleq D_t^{\rm raw} + \sum_{\ell=0}^{5} G_{\ell,t}(w_{\rm ref}) - G_{0,t}(z_0) \\
&= \sum_{\ell=1}^{5} G_{\ell,t}(z_\ell) + O(R^{-1}),
\end{aligned}
\end{equation}
noting that when heads are estimated from Stage~1, the correction terms carry estimation error.
Differentiating $G_{t,h}$ with respect to $z_\ell \in \R^d$ gives the $64\times d$ Jacobian (right-multiplied by $B^\top$ in $127$-dim centered coordinates):
\begin{equation}
\label{eq:tomo_jac}
\begin{aligned}
D_{z_\ell} G_{t,h}(z_\ell) &= E_t\Big[\underbrace{p_{t,h} M_h}_{\text{Value channel}} \\
&\quad + \underbrace{p_{t,h}(1-p_{t,h})(M_h z_\ell - a_{t,h}) k_{t,h}^\top}_{\text{Key-scoring channel}}\Big].
\end{aligned}
\end{equation}

\begin{proposition}[Key-Channel Rank Bound and Necessary Activation Condition]
\label{prop:tomo}
Consider the aggregated layer-$\ell$ Key-channel Jacobian $J_{K,t} = \sum_{h\in\mathcal{H}_\ell} a^{\rm out}_{t,h} k_{t,h}^\top$ from~\eqref{eq:tomo_jac} at layer $\ell \in \{1,\dots,5\}$ with $H_\ell=4$ heads, where $a^{\rm out}_{t,h} = p_{t,h}(1-p_{t,h}) E_t(M_h z_\ell - a_{t,h})$:
\begin{enumerate}
\item \textbf{Fixed-query upper bound:} If the readout query vector and relative lag $\Delta = t$ are held fixed across all control sequences using $2$ complementary masks, the Key-scoring vectors $\{k_{t,h}\}$ span a subspace of dimension at most $2 H_\ell = 8$, leaving at least $127-8=119$ centered directions without first-order Key-channel sensitivity (relying solely on the Value channel $E_t M_h$).
\item \textbf{Necessary condition for full Key-channel sensitivity:} Under multi-position queries varying $u_t$ and lags $t \in \{1,\dots,15\}$, having $\operatorname{span}\{P k_{t,h}\} = \operatorname{im}(P)$ (no nonzero centered direction lies in the joint null space of all rotated key projections) is \emph{necessary} for the aggregated Key-channel Jacobian $\{J_{K,t}\}$ to have full column rank on $\operatorname{im}(P)$, though not sufficient on its own because cross-head cancellation (e.g., $k_{t,1}=k_{t,2}$ with $a^{\rm out}_{t,1}=-a^{\rm out}_{t,2}$) can still induce rank deficiency.
\end{enumerate}
\end{proposition}

\noindent The proof and real OV singular-spectrum audit appear in \cref{app:proof_tomo}.
Empirically on \texttt{Pythia-14M}, all four multi-position proxy designs attained full numerical rank $127$ of the stacked Key-scoring vector matrix across all five layers (the selected blind proxy design had median four-point condition number $240.5$ across $64$ test sequences per target, plus separate reference and calibration queries).
In a separate known-Attention control on $16$ true hidden states, switching from fixed-query probing ($256$ sequences/target) to multi-position probing ($64$ test sequences/target) reduced the whitened tomography Jacobian condition number from $1{,}754.2$ to $210.7$ ($8.3\times$).

\section{Unified Four-Stage Recovery Algorithm}
\label{sec:algorithm}

Building on Propositions~\ref{prop:zerocarrier} and~\ref{prop:tomo}, we design a unified four-stage algorithm (\cref{alg:unified}) that recovers the $1{,}181{,}371$ stored folded coordinates of \texttt{Pythia-14M} from FP16 residual queries with no access to target weights or internal activations during fitting.

\begin{algorithm}[tb]
\caption{Unified Four-Stage FP16 Backbone Recovery}
\label{alg:unified}
\begin{small}\raggedright
\begin{algorithmic}[1]
\REQUIRE FP16 oracle $\mathcal{O}_{\F_{16}}$, arch.\ $(L,d,H_\ell,r,m_\ell)$, $R=256$, 4 half-masks.
\ENSURE $1{,}181{,}371$-dim folded parameters $\hat{\Theta}=(\hat{\Theta}_{\rm Attn},\hat{\Theta}_{\rm FFN})$.
\STATE \textbf{Stage 1 (Blind Attention):} Query $98{,}304$ seqs ($2{,}048/512/64$ ctx of len $16/64/512$ + $95{,}680$ len-$1$ ref); init $24$ random heads ($\mu=0$); warmup ($150$ ep.), lift $B_{\rm lin}\!\leftarrow\!\sum_h M_h$, run raw + W1 L-BFGS ($2{,}000+2{,}500$).
\STATE Apply normalized ridge Lie inversion~\eqref{eq:lie_decode}; detect dead/split heads, merge splits via regression weight, complete missing OV from $B_{\rm lin}$ residual, verify W1 descent; refine via W2/W3 AdamW+L-BFGS.
\STATE \textbf{Stage 2 (Layer Order):} Query $10{,}496$ seqs (2A); fit $64$-dim observable right-singular $[K_h;V_h]$ states; solve exact $6\times 4$ MILP ($10{,}626$ quadruples).
\STATE Build $m=7$ null-space prefixes (nullity $\ge 247$); query $7{,}168$ seqs (2B); maximize $720$-perm score $S(\pi) \to \hat{\Theta}_{\rm Attn}^{(0)}$.
\STATE \textbf{Stage 3 (Tomo+Peel):} Select min-weighted-Fisher multi-pos design; query $292{,}672$ seqs; run $630$-dim tangent GLS-LM ($4{,}352$ inputs) $\to (\hat{z}_1,\dots,\hat{z}_5)$.
\FOR{$\ell = 0$ {\bfseries to} $L-1$}
  \STATE Peel FFN layer $\ell$ via covariance-whitened AdamW ($9{,}600$) + L-BFGS ($600$).
\ENDFOR
\STATE Solve $3{,}073$-dim mean regression over $131{,}072$ tokens.
\STATE \textbf{Stage 4 (Even+Joint):} Lift $\sigma(t)=\frac{t}{2}+\psi(t)$ ($A_\ell=\frac{1}{2}V_\ell U_\ell$, $\tilde{c}_\ell=c_\ell+\frac{1}{2}V_\ell b_\ell$); run AdamW ($28{,}800$) + L-BFGS ($2{,}000$); apply $16{,}129\times 512$ Hadamard--Gram sign decoding~\eqref{eq:hadamard_sign}; re-run std.-GELU AdamW + L-BFGS.
\STATE Jointly refine all $1{,}181{,}371$ parameters with bilinear attention anchor ($\lambda_{\rm prior}=0.02$; $9{,}600$ AdamW + $1{,}000$ L-BFGS).
\STATE \textbf{return} $\hat{\Theta}$.
\end{algorithmic}
\end{small}
\end{algorithm}

\subsection{Stage 1: Random-Initialization Attention Recovery}
\label{sec:alg_stage1}
Stage~1 issues $98{,}304$ zero-carrier FP16 queries ($193{,}984$ total tokens: $2{,}048$, $512$, and $64$ context sequences of lengths $16$, $64$, and $512$, paired with $95{,}680$ length-$1$ reference queries at $R=256$) to observe the leading-order parallel head sum~\eqref{eq:parallel_attn_law}.
Fitting all $24$ unordered heads directly from random initialization exposes three optimization difficulties that we address algebraically:

\paragraph{1. Uniform-Linear Lifting and Avoiding Zero-Head Minima ($\mu=0$).}
Directly optimizing~\eqref{eq:parallel_attn_law} can stall when heads self-saturate ($p_{h,tt}\approx 1 \implies \mu_{h,t} - w_t \approx 0$), hiding wrong OV matrices at near-zero residual cost.
Writing $\bar{w}_t = \frac{1}{t}\sum_{i=1}^t w_i$ and $\delta_t = \bar{w}_t - w_t$, we lift~\eqref{eq:parallel_attn_law} by decoupling the uniform baseline into a free linear bypass $B_{\rm lin} \in \R^{d\times d}$:
\begin{equation}
\label{eq:unif_lift}
\begin{aligned}
\hat{y}_t &= E_t\Big(B_{\rm lin}\,\delta_t + \sum_{h=1}^{24} M_h\big(\mu_{h,t} - \bar{w}_t\big)\Big), \\
\mu_{h,t} &= \sum_{i=1}^t p_{h,ti} w_i,
\end{aligned}
\end{equation}
initialized at $B_{\rm lin} = \sum_{h=1}^{24} M_h$ (FP64 startup equivalence $1.02$--$1.11\times 10^{-15}$).
Importantly, adding quadratic weight decay inside the lifted model introduces a provable zero-head trap:

\begin{proposition}[Strict Blockwise Local Minimum at the Zero Head]
\label{prop:collapse}
In the zero-bias lifted model~\eqref{eq:unif_lift} with $B_{\rm lin}$ and all heads $k\neq h$ held fixed and uniformly bounded unit directions $w_i$, scaling head $h$'s four factors by $t \ge 0$, $(Q_h, K_h, O_h, V_h) \mapsto t(Q_h, K_h, O_h, V_h)$, yields $\Delta p_h = O(t^2)$ and $M_h = O(t^2)$, so head $h$'s output and smooth data-loss change are $O(t^4)$.
Under any strictly positive quadratic penalty $\mu(\norm{Q_h}_F^2+\norm{K_h}_F^2+\norm{O_h}_F^2+\norm{V_h}_F^2)$ ($\mu > 0$), the penalty grows as $\Theta(t^2)$, making $t=0$ a strict blockwise local minimum for head $h$.
\end{proposition}

\noindent Proof in \cref{app:proof_collapse} (this establishes blockwise local minimality rather than joint convergence or arbitrary-step attraction).
We therefore fix $\mu = 0$ and run $150$ warmup epochs before lifting, followed by $2{,}000$ raw and $2{,}500$ W1-whitened L-BFGS~\citep{nocedal2006numerical} steps to separate head directions from the uniform baseline.

\paragraph{2. Normalized Ridge Lie-Group Inversion.}
To first order near uniform attention (though not for nonlinear softmax, since $s\tanh(a/(2s)) \neq\allowbreak \tanh(a/2)$), transforming $(M_h, K_h^{\rm QK}) \mapsto (s_h M_h, s_h^{-1} K_h^{\rm QK})$ leaves $M_h \cdot \Delta p_h$ invariant, allowing heads to drift in both sign and scale along this 1D multiplicative orbit.
Because the independently optimized bypass approximates the unlifted sum $B_{\rm lin} \approx \sum_{h=1}^{24} s_h^{-1} \hat{M}_h$, we estimate the scales via normalized ridge regression ($\lambda = 10^{-6}$) on unit-Frobenius columns $\tilde{M}_h = \hat{M}_h / \max(\norm{\hat{M}_h}_F, 10^{-12})$ with $\tilde{G}_{ij} = \langle \tilde{M}_i, \tilde{M}_j \rangle_F$ and $\tilde{g}_i = \langle \tilde{M}_i, B_{\rm lin} \rangle_F$, then apply sign-preserving magnitude clamping to $[0.01, 100]$:
\begin{equation}
\label{eq:lie_decode}
\begin{aligned}
\tilde{\alpha} &= (\tilde{G} + \lambda I)^{-1} \tilde{g}, \qquad t_h = \frac{\tilde{\alpha}_h}{\max(\norm{\hat{M}_h}_F, 10^{-12})}, \\
\hat{\alpha}_h &= \operatorname{sign}_{\ge 0}(t_h)\,\operatorname{clip}_{[0.01,100]}(|t_h|), \\
M_h &\leftarrow \hat{\alpha}_h \hat{M}_h, \qquad K_h^{\rm QK} \leftarrow \hat{\alpha}_h^{-1} \hat{K}_h^{\rm QK}.
\end{aligned}
\end{equation}
In our unified run ($\kappa(\tilde{G}) = 21.91$, bypass relative residual dropping $5.080\% \to 2.516\%$), $0$ heads hit the clamp and $0$ required sign flips; algebraic bilinear conservation held to $4.75\times 10^{-15}$ (OV), $4.25\times 10^{-16}$ (QK), and $3.97\times 10^{-16}$ (norm product; \cref{app:proof_lie}).

\paragraph{3. Blind Split-Head Repair and Residual-Bypass Completion.}
On pretrained weights, two active student slots $(a,i)$ can exhibit nearly collinear centered attention maps ($|\rho_{ai}| > 0.98$) and opposing OV matrices, leaving one teacher head missing.
We detect dead slots ($\eta_h < 0.05$ or $\norm{M_h}_F < 10^{-4}$) and active splits ($|\rho_{ai}| > 0.98$ and merged rank-$32$ tail energy $<5\%$; formal definitions of $\eta_h, H_{ai}, \rho_{ai}$ in \cref{app:defs}) strictly blindly, merge each split using least-squares regression weighting $\hat{M}_{\rm rep} \leftarrow \operatorname{SVD}_{32}\big(\hat{M}_a + (H_{ai}/H_{aa})\hat{M}_i\big)$ (with inactive-slot subtraction), and estimate missing OV matrix(es) from the bypass residual $B_{\rm lin} - \sum_{h\in\mathcal{A}} \alpha_h \hat{M}_h$ over a fixed budget of $40$ alternating ridge-Gram / rank-$32$ SVD rounds (\cref{app:proof_split}).
On real \texttt{Pythia-14M}, this blindly isolates $\{3,10\}$ ($\rho = 0.999715$, OV cosine $-0.8733$, regression weight $0.997431$ onto representative slot~$10$, merged tail $0.0222\%$), rebirths slot~$3$ under verified W1 descent ($1.697 \to 0.728$; repaired slot activity $\eta=1.035$, max $|\rho|=0.227$), and refines all $24$ heads via two whitened AdamW~\citep{loshchilov2019adamw} + L-BFGS passes (W2, W3; $\mu=0$).

\subsection{Stage 2: Observable Clustering and Causal Ordering}
\label{sec:alg_stage2}
Stage~1 produces $24$ unordered heads.
To partition them into $6$ layers using $10{,}496$ asymmetric sequences probing $16$ target inputs (Stage~2A), observe that for head $h$ the stacked key/value map $A_h = [K_h; V_h] \in \R^{64\times 127}$ has a $63$-dim linear null space when row-full-rank ($62$-dim restricted to a tangent hyperplane under transversality; $24$ independently modeled spherical variables would thus incur up to $1{,}488$ null dimensions).
Parameterizing each head in its $64$-dim right-singular observable basis $U_h = \operatorname{orth}(A_h^\top)$ achieves full numerical rank $1{,}536/1{,}536$ on all $16/16$ inputs.
Scoring joint $127$-dim consistency ($256-127=129$ constraints when full-column-rank) across all $\binom{24}{4}=10{,}626$ quadruples and solving an exact $6\times 4$ MILP (zero duality gap, globally optimal cost $0.06684$) yields six rank-$127$ clusters ($\kappa = 4.10$--$7.51$; exact layer alignment is verified offline post-freeze).

To order the six clusters causally (Stage~2B), we construct perturbations across $m=7$ prefix tokens ($882$-dim tangent space), whose $635\times 882$ non-target Jacobian has nullity at least $247$ (all $48$ interventions measured numerical rank $635$ under FP64 SVD threshold $\sigma_k > 882\,\epsilon_{\rm mach}\,\sigma_{\max}$ with $\epsilon_{\rm mach}=2^{-52}$, though nonlinear prefix refinement reached its $200$-step cap on $48/48$ runs with Jacobian condition numbers median $3.44\times 10^7$, max $1.27\times 10^{12}$, min $\sigma \ge 5.12\times 10^{-13}$).
Querying $7{,}168$ paired FP16 sequences yields $298.7\times$ median estimated target-to-leak pulse SNR and a $6\times 6$ response matrix $C$ (\cref{app:defs}) with leakage ratio $\norm{\operatorname{tril}(C)}_F/\norm{\operatorname{triu}(C,1)}_F = 26.10\%$.
Maximizing the unconstrained permutation objective $S(\pi) = 2\sum_{i<j} C_{\pi(i),\pi(j)} - \sum_{i,j} C_{ij}$ over all $6!=720$ permutations selects the exact $6/6$ order with margin $0.4926$ ($4.8977$ vs.\ $4.4051$; \cref{fig:causal_tomo}a).

\subsection{Stage 3: Multi-Position Tomography and Whitened Peeling}
\label{sec:alg_stage3}
Among four candidate multi-position designs, we pick the one minimizing a blind weighted proxy Fisher cost averaged over four proxy states, $\tr S + 2(\tr S_{11}+\tr S_{55}) + \sum_\ell \tr(W_\ell^\top S_{\ell\ell} W_\ell)$ where $S = I^{-1}$ and $W_\ell$ spans $16$ weak directions (optimal vs.\ runner-up: $33{,}005.5$ vs.\ $34{,}926.2$; unweighted $\tr S$ selects the same design: $16{,}855.4$ vs.\ $18{,}098.2$).
We then query $292{,}672$ sequences ($(4{,}352+24+1)\times 64$ asymmetric tomography + $4{,}352$ single-token + $8{,}192$ multi-position training with log-uniform token RMS in $[0.5,4]$) and solve $630$-dim spherical-tangent GLS-LM ($4{,}352/4{,}352$ converged, mean $7.98$ iters) to obtain $(\hat{z}_1,\dots,\hat{z}_5)$ ($1.28\%$--$4.87\%$ per-layer medians).
We peel FFN layers $\ell=0,\dots,5$ via FFN covariance-whitened reparameterization ($\mathcal{L}_{\rm angle} + \gamma\mathcal{L}_{\rm proj} + \mu\mathcal{R}_{\rm reg}$ with $\gamma=0.01$, V-ridge warmup $\mu_V=0.05$, product refinement $\mu_p=0.02$, and spherical midpoint updates preserving predicted Euclidean norms to $5.3\times 10^{-15}$ on L0--L4; centered endpoint MSE on L5; formal definitions in \cref{app:defs}) and solve a $3{,}073$-dim linear mean regression over $131{,}072$ tokens (normal-equation residual $2.93\times 10^{-15}$, fit RMS $0.010765 \to 0.001542$).

\subsection{Stage 4: Even--Odd Lifting, Sign Decoding, and Joint Refinement}
\label{sec:alg_stage4}
Sequential peeling recovers $1{,}234/3{,}072$ neurons (leaving L2 at $12/512$ and L4 at $13/512$), while direct six-layer standard-GELU refinement stalls on input-sign traps because $\GELU(-t)$ shares the same even curvature as $\GELU(t)$ up to an affine shift $-t$.

\paragraph{Even--Odd GELU Lifting.}
Let $B \in \R^{127\times 128}$ be an orthonormal basis for $\operatorname{im}(P)$ ($B^\top B = P$, $BB^\top = I_{127}$), and write $x = Bz \in \R^{127}$.
Using the exact identity
\begin{equation}
\label{eq:gelu_even}
\begin{aligned}
\sigma(t) &= \frac{t}{2} + \psi(t), \\
\psi(t) &\triangleq \frac{t}{2}\operatorname{erf}\!\Big(\frac{t}{\sqrt{2}}\Big) = \psi(-t),
\end{aligned}
\end{equation}
each FFN layer ($V_\ell \in \R^{128\times 512}$, $U_\ell \in \R^{512\times 127}$) lifts identically into an even-activation network plus a free linear bypass $A_\ell \in \R^{128\times 127}$ and shifted constant $\tilde{c}_\ell$:
\begin{equation}
\label{eq:ffn_lifted}
\begin{aligned}
V_\ell \sigma(U_\ell x + b_\ell) + c_\ell &= V_\ell \psi(U_\ell x + b_\ell) + A_\ell x + \tilde{c}_\ell, \\
A_\ell = \tfrac{1}{2} V_\ell U_\ell, &\qquad \tilde{c}_\ell = c_\ell + \tfrac{1}{2} V_\ell b_\ell,
\end{aligned}
\end{equation}
verified to FP64 functional equivalence $4.61\times 10^{-16}$ (multi-token; in code, L0--L4 store centered constants while mean offsets aggregate into L5).
Because $\psi(-t)=\psi(t)$ is invariant to flipping $(u_{\ell,j}, b_{\ell,j})$, joint six-layer optimization ($28{,}800$ AdamW steps with hidden-state weight annealed $0.5 \to 0$ over $600$ epochs, followed by $2{,}000$ unanchored L-BFGS steps) advances signed recovery from $1{,}234$ to $2{,}577$ ($2{,}689$ unsigned).

\paragraph{Centered $16{,}129\times 512$ Hadamard--Gram Sign Decoding.}
Folding $A_\ell$ back into standard GELU requires assigning signs $s_{\ell,j} \in \{\pm 1\}$ on the centered output subspace $V_{c,\ell} = B V_\ell \in \R^{127\times 512}$, $A_{c,\ell} = B A_\ell \in \R^{127\times 127}$ so that $\frac{1}{2}\sum_j s_{\ell,j} v_{c,\ell,j} u_{\ell,j}^\top \approx A_{c,\ell}$.
This $16{,}129\times 512$ ($127^2\times 512$) matrix ridge problem collapses to a $512\times 512$ Hadamard--Gram system (\cref{app:proof_sign}):
\begin{equation}
\label{eq:hadamard_sign}
\begin{aligned}
G_\ell &= \tfrac{1}{4}(V_{c,\ell}^\top V_{c,\ell}) \odot (U_\ell U_\ell^\top), \\
r_\ell &= \tfrac{1}{2}\diag\big(V_{c,\ell}^\top A_{c,\ell} U_\ell^\top\big), \\
\hat{s}_\ell &= \operatorname{sign}_{\ge 0}\!\big((G_\ell + \lambda_\ell I)^{-1} r_\ell\big),
\end{aligned}
\end{equation}
with $\lambda_\ell = 10^{-6}\operatorname{mean}(\diag G_\ell)$, applied to $(u_{\ell,j}, b_{\ell,j})$ along with the reverse bias translation on $\tilde{c}_\ell$.
Because thresholding the continuous ridge solution is heuristic and the optimized bypass need not admit an exact $\{\pm 1\}$ decomposition (post-decode centered bypass relative residuals are $35.78\%$, $28.36\%$, $36.87\%$, $31.56\%$, $49.09\%$, and $21.34\%$ across L0--L5), folding back produces a transient functional jump ($1.233\% \to 6.148\%$).
Among $2{,}689$ strong unsigned matches ($>0.95$), the decoder flipped $116$ input directions, correcting $112$ and introducing $4$ errors ($+108$ net signed hits: $2{,}577 \to 2{,}685$; across all $3{,}072$ neurons, $197$ flips yielded $163$ improvements and $34$ degradations, $82.74\%$).
A matched standard-GELU pass ($28{,}800$ AdamW + $2{,}000$ L-BFGS, fixed blind Attention) eliminates the mismatch ($0.913\%$) and reaches $2{,}907/3{,}072$ hits (Stage~4c).

\paragraph{Regularized Joint Refinement.}
Finally, we unfreeze all $1{,}181{,}371$ parameters ($9{,}600$ AdamW + $1{,}000$ L-BFGS steps) minimizing the sum of single- and multi-position endpoint losses plus a weak ($\lambda_{\rm prior}=0.02$) relative squared-deviation anchor $\mathcal{L}_{\rm prior}$ (\cref{app:defs}) on Stage-1 unbiased OV, static QK, and rotary QK real/imaginary bilinear products (excluding the $40$ attention bias coordinates per head, $960$ total across $24$ heads, so the penalty does not constrain biases).
All three global L-BFGS phases executed to their step budgets ($2{,}000$, $2{,}000$, $1{,}000$), reaching training dual-endpoint loss sum $2.092\times 10^{-4}$ (excluding penalty), retaining every Stage-4c neuron ($0$ lost, $+8$ added) to achieve \textbf{$2{,}915/3{,}072$ ($94.89\%$)} directional recovery and \textbf{$0.866\%$} held-out residual relF.

\section{Experiments}
\label{sec:experiments}

\subsection{Experimental Setup and Evaluation Protocol}
\label{sec:exp_setup}
\paragraph{Target Model and Result Provenance.}
We evaluate on the unmodified pretrained \texttt{EleutherAI/\allowbreak pythia-14m} checkpoint served with FP16 weights, inputs, and outputs (\texttt{torch.\allowbreak float16}), Flash SDPA, \texttt{use\_\allowbreak cache=False}, TF32 disabled, and FP16 reduced-precision reductions disabled, on a single NVIDIA RTX~5080 (16~GiB VRAM).
Across all $409{,}152$ queries ($408{,}640$ attack $+ 512$ post-freeze evaluation) and $63{,}200$ monitored tensors, the oracle produced $0$ NaN and $0$ Inf values.
All main end-to-end metrics in \cref{tab:e2e,tab:perlayer,tab:queries,fig:zeroov,fig:causal_tomo,fig:ffn_recovery} come from one unified blind run (online querying and offline FP32/FP64 fitting executed in isolated processes with zero access to target weights or internal activations during fitting; fresh held-out sampling and scoring ran strictly after freezing parameters to disk).
We note transparently that design choices were explored on the same public checkpoint during earlier development, and that three auxiliary diagnostics cited in \cref{sec:principles,app:impl} come from separate controls outside the unified service: (i)~the known-Attention tomography condition-number control ($1{,}754.2 \to 210.7$), (ii)~synthetic observation-law and synthetic head/order checks, and (iii)~Stage-1 intermediate checkpoint scoring (whose six saved parameter packs match the unified Stage-1 intermediate packs byte-for-byte).

\paragraph{Evaluation Metrics and Scoring Definitions.}
We explicitly distinguish structural/directional agreement, parameter magnitude error, and held-out residual fidelity:
(i)~\emph{Attention}: global 1-to-1 signed Hungarian matching maximizing OV cosine yields both $24/24$ head assignment and $6/6$ exact layer order (counting layers whose four matched heads all belong to that layer); we report OV $\relF$, zero-lag QK cosine, augmented QK $\relF$ (including biases and all rotary bands), and offline 3-point softmax probability $\relF$ evaluated on $2{,}048$ normalized Gaussian triplets (half at contiguous positions $(0,1,2)$, half at random lags up to $511$; zero extra black-box queries).
(ii)~\emph{FFN}: per layer, signed Hungarian matching~\citep{kuhn1955hungarian} maximizes $\sum_j (\cos(u_j, u_{*j}) + \cos(v_j, v_{*j}))/2$ on full $V_\ell$, then counts pairs where \emph{both} cosines strictly exceed threshold ($0.95$ or $0.99$); unsigned matching takes absolute cosines before independent re-matching. Under the same signed assignment, we report global parameter $\relF$ for $U, V, b, c$.
(iii)~\emph{Held-out residual fidelity}: evaluated on $512$ fresh random sequences of length $16$ ($8{,}192$ tokens; normalized Gaussian directions with log-uniform per-token RMS in $[0.5,4]$, FP16-quantized, $0$ overlap with attack queries), benchmarked against the measured \emph{true-weight forward discrepancy} ($0.547\%$ $\relF$, MSE $1.003\times 10^{-4}$, max per-token error $11.09\%$) between folded FP32 evaluation of the true deployment weights and native FP16 oracle responses.

\begin{table*}[t]
\caption{Stage-by-stage end-to-end FP16 recovery on unmodified \texttt{EleutherAI/pythia-14m} ($1{,}181{,}371$ stored folded coordinates). FFN hits report strict layer-wise signed dual-cosine $>0.95$ on full $V_\ell$; Stages~1--2 recover Attention only (--). Functional error reports all-position residual $\relF$ on $512$ random length-$16$ embedding sequences alongside the measured true-weight forward discrepancy ($0.547\%$).}
\label{tab:e2e}
\vskip 0.08in
\begin{center}
\begin{small}
\resizebox{\textwidth}{!}{%
\begin{tabular}{@{}lccccccccccccc@{}}
\toprule
\multirow{2}{*}{\textbf{Pipeline Stage}} & \multirow{2}{*}{\textbf{Order / Assign}} & \multicolumn{2}{c}{\textbf{OV relF (\%)}} & \textbf{QK cos} & \multicolumn{2}{c}{\textbf{3-Pt Prob (\%)}} & \multicolumn{6}{c}{\textbf{FFN Signed Dual-Cos $>0.95$ (/512)}} & \textbf{Total FFN} / \\
\cmidrule(lr){3-4}\cmidrule(lr){6-7}\cmidrule(lr){8-13}
& & Med & Max & $>0.99$ & Med & Max & L0 & L1 & L2 & L3 & L4 & L5 & \textbf{Held-Out relF} \\
\midrule
Stage 1 (Blind Attn) & Unordered & 1.334 & 4.651 & 24/24 & 0.842 & 6.565 & -- & -- & -- & -- & -- & -- & -- \\
Stage 2 (Layer Order) & \textbf{6/6} \,/\, \textbf{24/24} & 1.334 & 4.651 & 24/24 & 0.842 & 6.565 & -- & -- & -- & -- & -- & -- & -- \\
Stage 3 (Peeling) & 6/6 \,/\, 24/24 & 1.334 & 4.651 & 24/24 & 0.842 & 6.565 & 326 & 435 & 12 & 370 & 13 & 78 & 1,234 (40.2\%) \,/\, 8.182\% \\
Stage 4a (Even Lift) & 6/6 \,/\, 24/24 & 1.334 & 4.651 & 24/24 & 0.842 & 6.565 & 439 & 491 & 403 & 452 & 339 & 453 & 2,577 (83.9\%) \,/\, 1.233\% \\
Stage 4b (Sign Decode) & 6/6 \,/\, 24/24 & 1.334 & 4.651 & 24/24 & 0.842 & 6.565 & 439 & 501 & 421 & 462 & 385 & 477 & 2,685 (87.4\%) \,/\, 6.148\% \\
Stage 4c (Std.\ GELU) & 6/6 \,/\, 24/24 & 1.334 & 4.651 & 24/24 & 0.842 & 6.565 & 499 & 503 & 472 & 474 & 470 & 489 & 2,907 (94.6\%) \,/\, 0.913\% \\
\midrule
\textbf{Final (Joint Ref.)} & \textbf{6/6 \,/\, 24/24} & \textbf{1.375} & \textbf{4.450} & \textbf{24/24} & \textbf{1.180} & \textbf{6.802} & \textbf{499} & \textbf{504} & \textbf{475} & \textbf{475} & \textbf{472} & \textbf{490} & \textbf{2,915 (94.9\%) \,/\, 0.866\%} \\
\midrule
\textit{True-Weight Forward Ref.} & \textit{6/6 \,/\, 24/24} & \textit{0.000} & \textit{0.000} & \textit{24/24} & \textit{0.000} & \textit{0.000} & \textit{512} & \textit{512} & \textit{512} & \textit{512} & \textit{512} & \textit{512} & \textit{3,072 (100\%) \,/\, 0.547\%} \\
\bottomrule
\end{tabular}%
}
\end{small}
\end{center}
\vskip -0.14in
\end{table*}

\subsection{Stage-by-Stage FP16 Recovery Results}
\label{sec:exp_e2e}
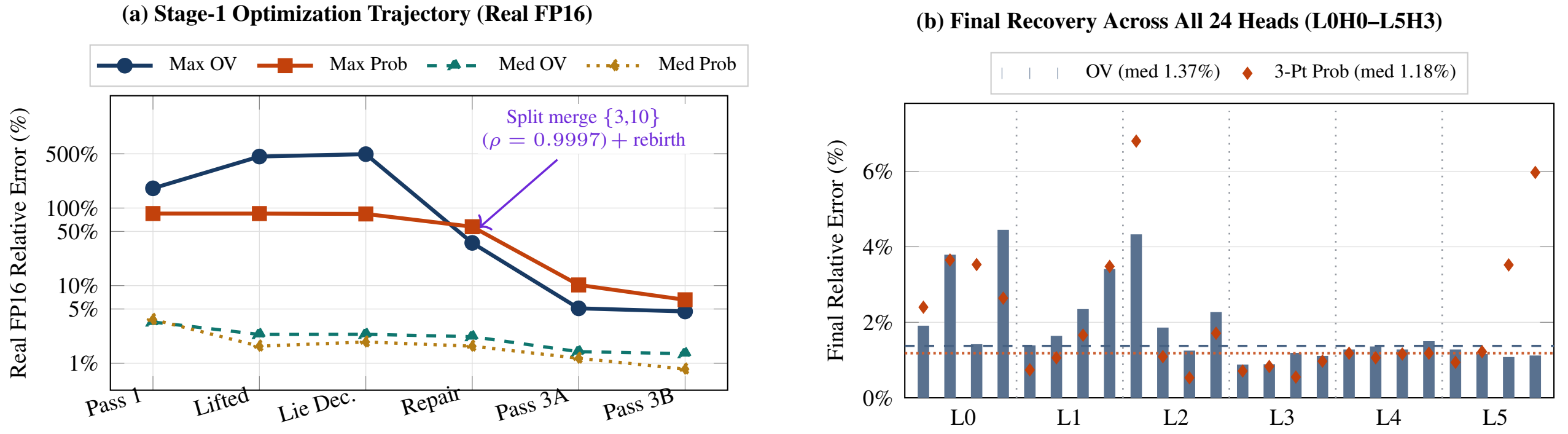
\begin{figure*}[t]
\centering
\begin{minipage}[t]{0.48\textwidth}
\centering
\begin{tikzpicture}
\begin{axis}[
  width=\linewidth,
  height=4.75cm,
  ymode=log,
  ymin=0.45, ymax=2800,
  xmin=0.6, xmax=6.4,
  xtick={1,2,3,4,5,6},
  xticklabels={Pass 1, Lifted, Lie Dec., Repair, Pass 3A, Pass 3B},
  xticklabel style={font=\scriptsize, rotate=16, anchor=east},
  ytick={1, 5, 10, 50, 100, 500},
  yticklabels={1\%, 5\%, 10\%, 50\%, 100\%, 500\%},
  yticklabel style={font=\scriptsize},
  ylabel={Real FP16 Relative Error (\%)},
  ylabel style={font=\scriptsize, yshift=-2pt},
  grid=major,
  grid style={line width=0.25pt, draw=gray!25},
  legend style={
    at={(0.50, 1.03)}, anchor=south,
    font=\tiny, draw=gray!40, fill=white,
    legend columns=4, column sep=2.5pt, inner sep=1.5pt,
    /tikz/every even column/.append style={column sep=3.5pt}
  },
  clip=false
]
% Max OV relF
\addplot[color=cNavy, line width=1.2pt, mark=*, mark size=1.8pt] coordinates {
  (1, 179.39) (2, 460.76) (3, 494.28) (4, 35.54) (5, 5.10) (6, 4.65)
};
\addlegendentry{Max OV}

% Max Prob relF
\addplot[color=cCoral, line width=1.2pt, mark=square*, mark size=1.7pt] coordinates {
  (1, 84.87) (2, 84.82) (3, 83.90) (4, 57.44) (5, 10.21) (6, 6.57)
};
\addlegendentry{Max Prob}

% Median OV relF
\addplot[color=cTeal, line width=1.0pt, dashed, mark=triangle*, mark size=1.8pt] coordinates {
  (1, 3.40) (2, 2.35) (3, 2.36) (4, 2.20) (5, 1.41) (6, 1.33)
};
\addlegendentry{Med OV}

% Median Prob relF
\addplot[color=cGold, line width=1.0pt, dotted, mark=diamond*, mark size=1.8pt] coordinates {
  (1, 3.66) (2, 1.66) (3, 1.88) (4, 1.66) (5, 1.16) (6, 0.84)
};
\addlegendentry{Med Prob}

% Callout for blind split repair cleanly placed in empty upper-right space
\draw[->, line width=0.65pt, cPurple] (axis cs:4.80, 420) -- (axis cs:4.06, 55);
\node[font=\tiny, cPurple, align=center, fill=white, inner sep=1.2pt] at (axis cs:5.05, 1050)
  {Split merge \{3,10\}\\($\rho=0.9997$)\,$+$ rebirth};

\node[font=\scriptsize\bfseries, anchor=south west] at (rel axis cs:0.0, 1.20)
  {(a) Stage-1 Optimization Trajectory (Real FP16)};
\end{axis}
\end{tikzpicture}
\end{minipage}
\hfill
\begin{minipage}[t]{0.50\textwidth}
\centering
\begin{tikzpicture}
\begin{axis}[
  width=\linewidth,
  height=4.75cm,
  ymin=0, ymax=7.8,
  xmin=0.3, xmax=24.7,
  xtick={2.5, 6.5, 10.5, 14.5, 18.5, 22.5},
  xticklabels={L0, L1, L2, L3, L4, L5},
  xticklabel style={font=\scriptsize},
  xtick style={draw=none},
  ytick={0, 2, 4, 6},
  yticklabels={0\%, 2\%, 4\%, 6\%},
  yticklabel style={font=\scriptsize},
  ylabel={Final Relative Error (\%)},
  ylabel style={font=\scriptsize, yshift=-2pt},
  grid=major,
  ymajorgrids=true,
  xmajorgrids=false,
  grid style={line width=0.25pt, draw=gray!25},
  legend style={
    at={(0.50, 1.03)}, anchor=south,
    font=\tiny, draw=gray!40, fill=white,
    legend columns=2, column sep=5pt, inner sep=1.5pt
  },
  clip=false
]
% Subtle layer dividers
\draw[dotted, line width=0.5pt, cGray!65] (axis cs:4.5, 0) -- (axis cs:4.5, 7.6);
\draw[dotted, line width=0.5pt, cGray!65] (axis cs:8.5, 0) -- (axis cs:8.5, 7.6);
\draw[dotted, line width=0.5pt, cGray!65] (axis cs:12.5, 0) -- (axis cs:12.5, 7.6);
\draw[dotted, line width=0.5pt, cGray!65] (axis cs:16.5, 0) -- (axis cs:16.5, 7.6);
\draw[dotted, line width=0.5pt, cGray!65] (axis cs:20.5, 0) -- (axis cs:20.5, 7.6);

% Final OV relF (%) across all 24 heads L0H0..L5H3
\addplot[ycomb, line width=3.5pt, color=cNavy!72] coordinates {
  (1, 1.91) (2, 3.79) (3, 1.42) (4, 4.45)
  (5, 1.39) (6, 1.64) (7, 2.35) (8, 3.41)
  (9, 4.33) (10, 1.86) (11, 1.25) (12, 2.27)
  (13, 0.88) (14, 0.89) (15, 1.19) (16, 1.11)
  (17, 1.28) (18, 1.36) (19, 1.28) (20, 1.50)
  (21, 1.28) (22, 1.16) (23, 1.08) (24, 1.12)
};
\addlegendentry{OV (med 1.37\%)}

% Final 3-point probability relF (%) across all 24 heads
\addplot[only marks, mark=diamond*, mark size=1.75pt, color=cCoral] coordinates {
  (1, 2.40) (2, 3.65) (3, 3.53) (4, 2.64)
  (5, 0.74) (6, 1.06) (7, 1.66) (8, 3.48)
  (9, 6.80) (10, 1.09) (11, 0.53) (12, 1.71)
  (13, 0.71) (14, 0.83) (15, 0.55) (16, 0.97)
  (17, 1.18) (18, 1.06) (19, 1.16) (20, 1.18)
  (21, 0.94) (22, 1.22) (23, 3.52) (24, 5.97)
};
\addlegendentry{3-Pt Prob (med 1.18\%)}

% Dashed overall median reference lines
\draw[dashed, line width=0.65pt, cNavy!80] (axis cs:0.3, 1.375) -- (axis cs:24.7, 1.375);
\draw[densely dotted, line width=0.75pt, cCoral!85] (axis cs:0.3, 1.180) -- (axis cs:24.7, 1.180);

\node[font=\scriptsize\bfseries, anchor=south west] at (rel axis cs:0.0, 1.20)
  {(b) Final Recovery Across All 24 Heads (L0H0--L5H3)};
\end{axis}
\end{tikzpicture}
\end{minipage}
\caption{Attention recovery in FP16 on unmodified \texttt{Pythia-14M}. (a) Stage-1 optimization trajectory across its six internal steps (evaluated on the six byte-identical Stage-1 parameter checkpoints): blind split-head repair drops worst-case OV error from $494.3\%$ to $35.5\%$, and two-stage whitened AdamW+L-BFGS reaches max OV error $4.651\%$ (median $1.334\%$) and max 3-point probability error $6.565\%$ (median $0.842\%$). (b) Final per-head fidelity after joint refinement across all $24$ heads (grouped by recovered layers L0--L5): max OV error $4.450\%$ (median $1.375\%$), max 3-point probability error $6.802\%$ (median $1.180\%$), and minimum zero-lag QK cosine $0.99849$ (augmented QK bias errors remain larger; \cref{tab:all24heads}).}
\label{fig:zeroov}
\end{figure*}

\begin{figure*}[t]
\centering
\begin{minipage}[t]{0.46\textwidth}
\centering
\begin{tikzpicture}[scale=0.73, every node/.style={transform shape}]
  \node[font=\small\bfseries, anchor=south west] at (-0.75, 6.22)
    {(a) Real FP16 $6\times 6$ Causal Matrix (Stage 2B)};

  \def\drawcell#1#2#3#4#5{%
    \fill[cNavy!#4!white] (#1, #2) rectangle ++(1, 1);
    \draw[white, line width=0.6pt] (#1, #2) rectangle ++(1, 1);
    \node[font=\footnotesize, text=#5] at (#1+0.5, #2+0.5) {#3};
  }
  % Row 0 (L0, cl 0) -> y=5
  \drawcell{0}{5}{.253}{30}{black}
  \drawcell{1}{5}{.460}{54}{white}
  \drawcell{2}{5}{.508}{59}{white}
  \drawcell{3}{5}{.551}{64}{white}
  \drawcell{4}{5}{.637}{74}{white}
  \drawcell{5}{5}{.602}{70}{white}
  % Row 1 (L1, cl 2) -> y=4
  \drawcell{0}{4}{.166}{19}{black}
  \drawcell{1}{4}{.037}{5}{black}
  \drawcell{2}{4}{.284}{33}{black}
  \drawcell{3}{4}{.259}{30}{black}
  \drawcell{4}{4}{.239}{28}{black}
  \drawcell{5}{4}{.235}{27}{black}
  % Row 2 (L2, cl 5) -> y=3
  \drawcell{0}{3}{.151}{18}{black}
  \drawcell{1}{3}{.037}{5}{black}
  \drawcell{2}{3}{.054}{7}{black}
  \drawcell{3}{3}{.375}{44}{white}
  \drawcell{4}{3}{.293}{34}{black}
  \drawcell{5}{3}{.274}{32}{black}
  % Row 3 (L3, cl 4) -> y=2
  \drawcell{0}{2}{.154}{18}{black}
  \drawcell{1}{2}{.033}{4}{black}
  \drawcell{2}{2}{.053}{6}{black}
  \drawcell{3}{2}{.049}{6}{black}
  \drawcell{4}{2}{.857}{96}{white}
  \drawcell{5}{2}{.678}{79}{white}
  % Row 4 (L4, cl 3) -> y=1
  \drawcell{0}{1}{.170}{20}{black}
  \drawcell{1}{1}{.041}{5}{black}
  \drawcell{2}{1}{.050}{6}{black}
  \drawcell{3}{1}{.040}{5}{black}
  \drawcell{4}{1}{.079}{9}{black}
  \drawcell{5}{1}{.498}{58}{white}
  % Row 5 (L5, cl 1) -> y=0
  \drawcell{0}{0}{.159}{19}{black}
  \drawcell{1}{0}{.032}{4}{black}
  \drawcell{2}{0}{.057}{7}{black}
  \drawcell{3}{0}{.046}{6}{black}
  \drawcell{4}{0}{.077}{9}{black}
  \drawcell{5}{0}{.113}{13}{black}

  % Staircase separating strict upper triangle from diag+lower
  \draw[cCoral, line width=1.5pt]
    (1,6) -- (1,5) -- (2,5) -- (2,4) -- (3,4) -- (3,3) -- (4,3) -- (4,2) -- (5,2) -- (5,1) -- (6,1);
  \draw[black!75, line width=0.8pt] (0,0) rectangle (6,6);

  \foreach \i/\lbl in {0/L0, 1/L1, 2/L2, 3/L3, 4/L4, 5/L5} {
    \node[font=\footnotesize\bfseries] at (\i+0.5, -0.35) {\lbl};
    \node[font=\footnotesize\bfseries, anchor=east] at (-0.12, 5.5-\i) {\lbl};
  }
  \node[font=\footnotesize] at (3.0, -0.88) {Responding Cluster (Optimal Perm.\ $(0,2,5,4,3,1)$)};
  \node[font=\footnotesize, rotate=90] at (-1.02, 3.0) {Perturbed Cluster};
  \node[font=\scriptsize, cCoral!90!black, anchor=west] at (-0.15, -1.42)
    {Margin: \textbf{0.493} (6/6); pulse SNR: \textbf{299$\times$}; leak: \textbf{26.1\%}};
\end{tikzpicture}
\end{minipage}
\hfill
\begin{minipage}[t]{0.52\textwidth}
\centering
\begin{tikzpicture}
\begin{axis}[
  width=\linewidth,
  height=5.20cm,
  ybar=1.2pt,
  bar width=4.6pt,
  ymin=0, ymax=15.5,
  xmin=0.45, xmax=5.55,
  xtick={1,2,3,4,5},
  xticklabels={$z_1$, $z_2$, $z_3$, $z_4$, $z_5$},
  xticklabel style={font=\scriptsize},
  ytick={0, 3, 6, 9, 12, 15},
  yticklabels={0\%, 3\%, 6\%, 9\%, 12\%, 15\%},
  yticklabel style={font=\scriptsize},
  ylabel={Median Relative $L_2$ Error (\%)},
  ylabel style={font=\scriptsize, yshift=-2pt},
  grid=major,
  ymajorgrids=true,
  xmajorgrids=false,
  grid style={line width=0.25pt, draw=gray!25},
  legend style={
    at={(0.02,0.98)}, anchor=north west,
    font=\tiny, draw=gray!40, fill=white, fill opacity=0.95,
    legend columns=2, column sep=3pt, inner sep=2pt
  },
  clip=false
]
\addplot[fill=cCoral!65, draw=cCoral!90!black, line width=0.4pt] coordinates {
  (1, 3.26) (2, 5.75) (3, 6.21) (4, 8.12) (5, 11.83)
};
\addlegendentry{Peeling}

\addplot[fill=cNavy!70, draw=cNavy!90!black, line width=0.4pt] coordinates {
  (1, 3.13) (2, 4.83) (3, 1.28) (4, 3.36) (5, 4.87)
};
\addlegendentry{Blind Tomo}

\addplot[fill=cGold!75, draw=cGold!90!black, line width=0.4pt] coordinates {
  (1, 3.96) (2, 4.86) (3, 2.86) (4, 3.46) (5, 4.14)
};
\addlegendentry{Even Lift}

\addplot[fill=cTeal!75, draw=cTeal!90!black, line width=0.4pt] coordinates {
  (1, 1.86) (2, 2.88) (3, 1.87) (4, 2.51) (5, 2.99)
};
\addlegendentry{Final Joint}

\node[font=\scriptsize\bfseries, anchor=south west] at (rel axis cs:0.0, 1.03)
  {(b) Internal Hidden-State Error Across Stages ($z_1\dots z_5$)};
\end{axis}
\end{tikzpicture}
\end{minipage}
\caption{Stage-2 causal ordering and Stage 3--4 internal hidden-state recovery on FP16 \texttt{Pythia-14M}. (a) Exact $6\times 6$ causal response matrix from $m=7$ prefix knock-in perturbations (Stage 2B), ordered by the unconstrained optimum $(0,2,5,4,3,1)$ over all $720$ permutations; the red staircase separates strict upper-triangular downstream responses ($0.235$--$0.857$) from diagonal/lower entries ($0.032$--$0.170$; $0.253$ on $(0,0)$; leakage ratio $26.10\%$, median pulse SNR $298.7\times$). (b) Per-layer median relative $L_2$ error on $z_1\dots z_5$ across $256$ single-token inputs excluded from FFN training (exact values in \cref{tab:rollout}): multi-position blind tomography ($1.28\%$--$4.87\%$) seeds peeling ($3.26\%$--$11.83\%$), even--odd lifting reduces depth drift ($2.86\%$--$4.86\%$), and final joint refinement brings worst-layer median error down from $4.875\%$ to $2.99\%$ ($z_3$ shifts $1.28\% \to 1.87\%$ while the other four layers improve; radii $0.13\%$--$0.31\%$).}
\label{fig:causal_tomo}
\end{figure*}
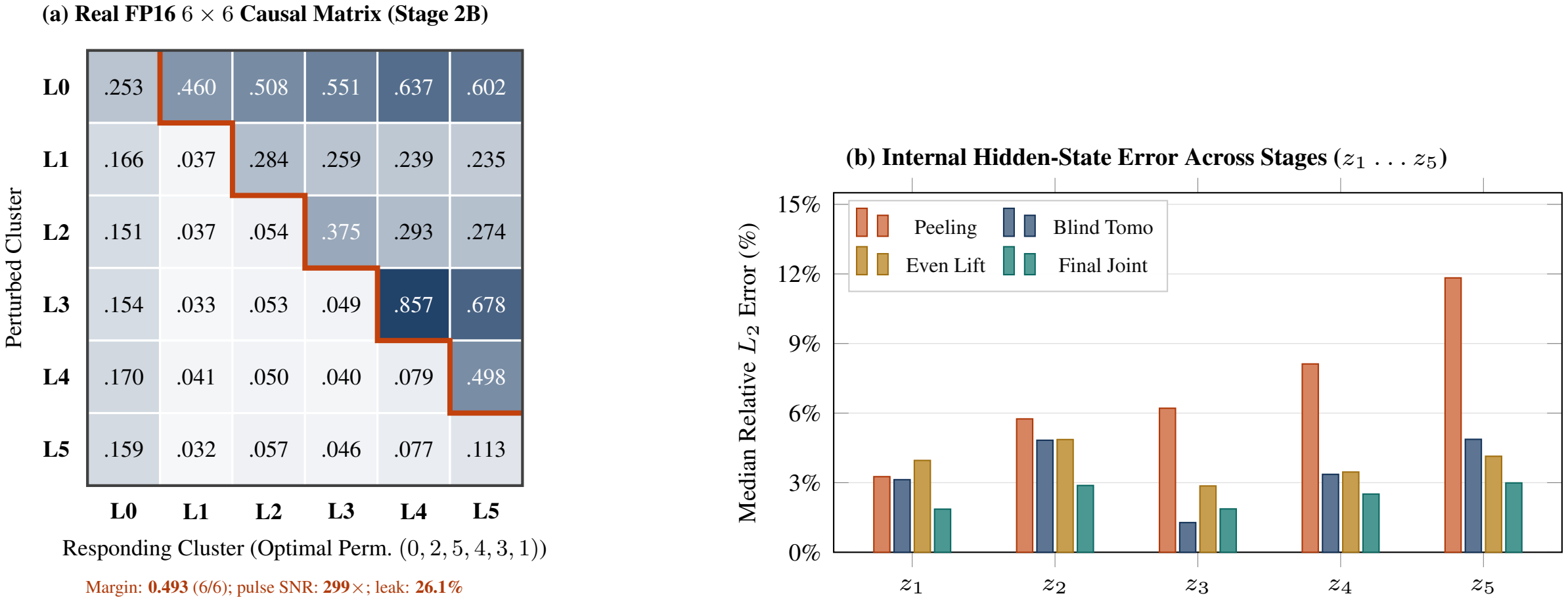

\begin{figure*}[t]
\centering
\begin{minipage}[t]{0.55\textwidth}
\centering
\begin{tikzpicture}
\begin{axis}[
  width=\linewidth,
  height=5.05cm,
  ybar=1.2pt,
  bar width=4.6pt,
  ymin=0, ymax=735,
  xmin=0.45, xmax=6.55,
  xtick={1,2,3,4,5,6},
  xticklabels={L0, L1, L2, L3, L4, L5},
  xticklabel style={font=\scriptsize},
  ytick={0, 128, 256, 384, 512},
  yticklabel style={font=\scriptsize},
  ylabel={Signed Dual-Cos $>0.95$ Hits (/512)},
  ylabel style={font=\scriptsize, yshift=-2pt},
  grid=major,
  ymajorgrids=true,
  xmajorgrids=false,
  grid style={line width=0.25pt, draw=gray!25},
  legend style={
    at={(0.5, 0.98)}, anchor=north,
    font=\tiny, draw=gray!40, fill=white, fill opacity=0.96,
    legend columns=3, column sep=3pt, inner sep=1.8pt,
    /tikz/every even column/.append style={column sep=4pt}
  },
  clip=false
]
\addplot[fill=cCoral!65, draw=cCoral!90!black, line width=0.4pt] coordinates {
  (1, 326) (2, 435) (3, 12) (4, 370) (5, 13) (6, 78)
};
\addlegendentry{Peel}

\addplot[fill=cGold!75, draw=cGold!90!black, line width=0.4pt] coordinates {
  (1, 439) (2, 491) (3, 403) (4, 452) (5, 339) (6, 453)
};
\addlegendentry{Even Lift}

\addplot[fill=cNavy!65, draw=cNavy!90!black, line width=0.4pt] coordinates {
  (1, 439) (2, 501) (3, 421) (4, 462) (5, 385) (6, 477)
};
\addlegendentry{Sign Dec.}

\addplot[fill=cPurple!65, draw=cPurple!90!black, line width=0.4pt] coordinates {
  (1, 499) (2, 503) (3, 472) (4, 474) (5, 470) (6, 489)
};
\addlegendentry{Std.\ GELU}

\addplot[fill=cTeal!80, draw=cTeal!90!black, line width=0.4pt] coordinates {
  (1, 499) (2, 504) (3, 475) (4, 475) (5, 472) (6, 490)
};
\addlegendentry{Final Joint}

\draw[dotted, line width=0.7pt, cGray] (axis cs:0.45, 512) -- (axis cs:6.55, 512);

\node[font=\scriptsize\bfseries, anchor=south west] at (rel axis cs:0.0, 1.03)
  {(a) Per-Layer FFN Recovery Across Pipeline Stages};
\end{axis}
\end{tikzpicture}
\end{minipage}
\hfill
\begin{minipage}[t]{0.43\textwidth}
\centering
\begin{tikzpicture}
\begin{axis}[
  width=\linewidth,
  height=5.05cm,
  ymode=log,
  ymin=0.35, ymax=68,
  xmin=0.6, xmax=5.4,
  xtick={1,2,3,4,5},
  xticklabels={Peel, Even\\Lift, Sign\\Dec., Std.\\GELU, Final\\Joint},
  xticklabel style={font=\tiny, align=center},
  ytick={0.5, 1, 2, 5, 10, 20},
  yticklabels={0.5\%, 1\%, 2\%, 5\%, 10\%, 20\%},
  yticklabel style={font=\scriptsize},
  ylabel={Held-Out Functional relF (\%)},
  ylabel style={font=\scriptsize, yshift=-2pt},
  grid=major,
  grid style={line width=0.25pt, draw=gray!25},
  legend style={
    at={(0.98, 0.98)}, anchor=north east,
    font=\tiny, draw=gray!40, fill=white, fill opacity=0.96,
    inner sep=1.8pt, cells={anchor=west}
  },
  clip=false
]
\addplot[color=cNavy, line width=1.25pt, mark=*, mark size=2pt] coordinates {
  (1, 8.1815) (2, 1.2328) (3, 6.1476) (4, 0.9125) (5, 0.8659)
};
\addlegendentry{Held-Out relF}

\addplot[color=cTeal, dashed, line width=0.9pt] coordinates {
  (0.6, 0.5472) (5.4, 0.5472)
};
\addlegendentry{True-Wt Ref.\ (0.55\%)}

\node[font=\tiny\bfseries, cNavy, anchor=south] at (axis cs:1, 9.2) {8.18\%};
\node[font=\tiny\bfseries, cNavy, anchor=north] at (axis cs:2, 1.06) {1.23\%};
\node[font=\tiny\bfseries, cCoral, anchor=west] at (axis cs:3.08, 6.5) {6.15\%};
\node[font=\tiny\bfseries, cNavy, anchor=south west] at (axis cs:4.02, 1.02) {0.91\%};

\draw[->, line width=0.6pt, cCoral] (axis cs:2.05, 18.0) -- (axis cs:2.90, 7.6);
\node[font=\tiny, cCoral, align=center, fill=white, inner sep=1pt] at (axis cs:1.68, 29.0)
  {Affine jump\\(+108 signs)};

\draw[->, line width=0.6pt, cTeal!90!black] (axis cs:4.64, 2.75) -- (axis cs:4.96, 1.00);
\node[font=\tiny\bfseries, cTeal!90!black, fill=white, inner sep=1pt] at (axis cs:4.45, 3.65)
  {\textbf{0.866\%} ($1.58\times$)};

\node[font=\scriptsize\bfseries, anchor=south west] at (rel axis cs:0.0, 1.03)
  {(b) Held-Out Residual Error vs.\ True-Wt Ref.};
\end{axis}
\end{tikzpicture}
\end{minipage}
\caption{Stage 3--4 FFN directional recovery and held-out residual fidelity on FP16 \texttt{Pythia-14M}. (a) Strict signed dual-cosine ($>0.95$, full $V_\ell$, layer-wise Hungarian matching) directional hits across L0--L5 through all five FFN stages: even--odd GELU lifting, centered $16{,}129\times 512$ sign decoding, standard-GELU refinement, and regularized joint refinement lift severely under-peeled middle layers (L2: $12\to 475$; L4: $13\to 472$) to $2{,}915/3{,}072$ ($94.89\%$, every layer $\ge 472/512$, retaining all $1{,}234$ Stage-3 teacher identities by Stage~4c and losing $0$ in final refinement; global signed weight $\relF$ remains $24.83\%$ for $U$ and $72.28\%$ for $V$). (b) All-position residual $\relF$ on $512$ fresh random length-$16$ embedding sequences: sign decoding flips $116$ of $2{,}689$ strong unsigned matches ($112$ corrected, $4$ degraded, $+108$ net) with a transient affine jump ($1.233\%\to 6.148\%$), after which refinement converges to $0.866\%$ ($1.58\times$ the $0.547\%$ true-weight forward discrepancy).}
\label{fig:ffn_recovery}
\end{figure*}
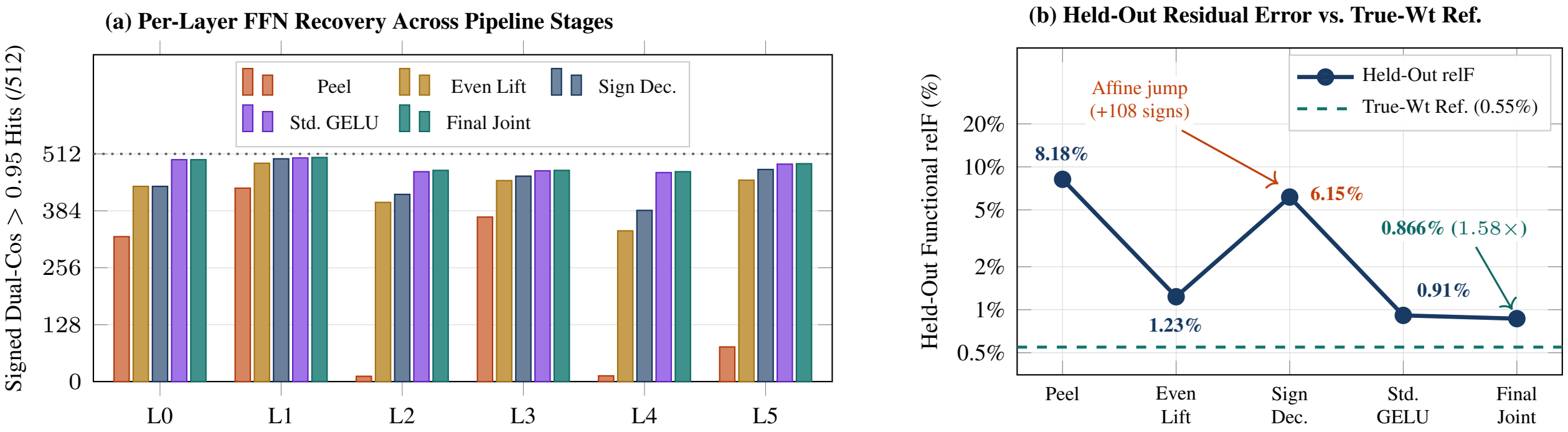

\cref{tab:e2e} and \cref{fig:zeroov,fig:causal_tomo,fig:ffn_recovery} trace our unified four-stage algorithm across the entire run.

\paragraph{Stages 1--2: Attention Recovery and Causal Ordering.}
From random initialization, Stage~1 recovers all $24/24$ attention heads with $1.334\%$ median ($4.651\%$ max) OV error, minimum zero-lag QK cosine $0.99859$, and $0.842\%$ median ($6.565\%$ max) 3-point probability error (\cref{fig:zeroov}a).
Inside Stage~1, blind split-head repair isolates $\{3,10\}$ ($\rho=0.999715$, merged tail $0.0222\%$), dropping max OV error from $494.3\%$ to $35.5\%$, before W2/W3 refinement reaches $4.651\%$.
Stage~2 partitions all $24/24$ heads into their exact $6$ layers ($0$ MILP duality gap) and recovers exact $6/6$ causal order $(0,2,5,4,3,1)$ with margin $0.4926$ ($4.8977$ vs.\ $4.4051$), $298.7\times$ median estimated pulse SNR, and $26.10\%$ matrix leakage ratio (\cref{fig:causal_tomo}a).
Final regularized joint refinement introduces an explicit Attention--FFN trade-off: worst-case OV error decreases ($4.651\% \to 4.450\%$), while OV median rises slightly ($1.334\% \to 1.375\%$; $11$ heads improve, $13$ degrade), minimum zero-lag QK cosine shifts to $0.99849$, and 3-point probability error increases on all $24/24$ heads ($0.842\% \to 1.180\%$ median, $+0.013$ to $+0.694$ percentage points), alongside $+8$ FFN hits and lower held-out residual error ($0.913\% \to 0.866\%$).
Augmented QK blocks including biases retain substantial error ($19.69\%$ median, $90.62\%$ max on L0H3, only $10/24$ with augmented cosine $>0.99$; full 24-head table in \cref{app:tables}).

% Figure 2: Stage-1 Trajectory & Final Per-Head Attention Fidelity (All 24 Heads)

\paragraph{Stages 3--4: Tomography, FFN Directional Recovery, and Magnitude Errors.}
Multi-position blind tomography (Stage~3) estimates all five internal normalized directions $z_1\dots z_5$ to $1.28\%$--$4.87\%$ per-layer median relative $L_2$ error (\cref{fig:causal_tomo}b).
Sequential peeling captures $1{,}234/3{,}072$ ($40.2\%$) neurons with severe under-recovery in L2 ($12/512$) and L4 ($13/512$).
Stage~4 lifts recovery without additional oracle queries:
(i)~even--odd GELU lifting (Stage~4a) advances signed hits to $2{,}577$ ($2{,}689$ unsigned; losing $2$ and adding $+1{,}345$ from Stage~3) and cuts held-out error from $8.182\%$ to $1.233\%$;
(ii)~centered $16{,}129\times 512$ Hadamard--Gram sign decoding (Stage~4b) flips $116$ of $2{,}689$ strong unsigned matches, correcting $112$ and introducing $4$ errors ($+108$ net to $2{,}685$ signed hits), while producing an expected transient functional jump ($1.233\% \to 6.148\%$, \cref{fig:ffn_recovery}b);
(iii)~standard-GELU refinement (Stage~4c) absorbs this jump ($0.913\%$) and reaches $2{,}907$ hits (adding $+222$ with $0$ lost from Stage~4b, and recovering all $1{,}234$ Stage-3 teacher identities);
and (iv)~final joint refinement reaches \textbf{$2{,}915/3{,}072$ ($94.89\%$)} signed directional hits ($0$ lost, $+8$ added from Stage~4c; every layer $\ge 472/512$; four-tier $.90/.95/.99/.999$ counts: $2{,}924 / 2{,}915 / 2{,}757 / 537$).
Crucially, the matching criterion measures directional agreement: under the same signed assignment, global weight-magnitude relative Frobenius errors remain substantial at \textbf{$24.83\%$ for $U$}, \textbf{$72.28\%$ for $V$}, \textbf{$60.46\%$ for $b$}, and \textbf{$49.85\%$ for $c$} (\cref{tab:perlayer,tab:ffn_detailed}).

\paragraph{Held-Out Residual Fidelity and Internal Free Rollout.}
On the $512$ fresh random length-$16$ embedding sequences ($8{,}192$ tokens), the final model attains \textbf{$0.866\%$} residual $\relF$ ($\text{MSE} = 2.510\times 10^{-4}$, max per-token relative error $11.82\%$), corresponding to $1.58\times$ in $\relF$ and $2.50\times$ in MSE relative to the true-weight forward discrepancy ($0.547\%$, MSE $1.003\times 10^{-4}$, max per-token error $11.09\%$).
On $256$ single-token inputs excluded from FFN training (previously queried during Stage-3 tomography, distinct from the $512$ post-freeze sequences; \cref{fig:causal_tomo}b), free forward rollout recovers $z_1\dots z_5$ to $1.86\%$--$2.99\%$ and radii $r_1\dots r_5$ to $0.13\%$--$0.31\%$: worst-layer direction median drops from $4.875\%$ (blind tomography) to $2.989\%$, improving on four layers ($z_1, z_2, z_4, z_5$) while $z_3$ shifts from $1.284\%$ to $1.874\%$.

% Figure 3: Stage-2 Causal Matrix & Stage 3-4 Internal Hidden-State Recovery

\subsection{Per-Layer Backbone Breakdown and Post-Hoc Error Decomposition}
\label{sec:exp_perlayer}
\cref{tab:perlayer} unifies per-layer Attention metrics, free-rollout state errors, FFN directional recovery ($.95$ and $.99$), and FFN weight-magnitude errors ($U, V$ $\relF$) directly in the main text.
Later layers L3--L5 achieve the tightest Attention OV errors (per-layer medians $1.00\%$--$1.32\%$, L4 max $1.503\%$), whereas boundary heads with larger augmented QK bias errors (L0H3, L2H0, L5H3) dominate the worst-case OV ($4.450\%$) and 3-point probability ($6.802\%$) tails (\cref{fig:zeroov}b).
Across FFN layers, directional agreement is consistently high ($92.2\%$--$98.4\%$ at $>0.95$; $77.5\%$--$98.0\%$ at $>0.99$), while $V$ magnitude errors vary widely across layers ($24.4\%$ in L1 up to $103.1\%$ in L3), underscoring why directional hit rates must be reported alongside global weight $\relF$.

\paragraph{Post-Hoc FFN Tail Error Decomposition.}
To understand why global weight $\relF$ remains large despite $94.89\%$ directional matching and $0.866\%$ residual error, we perform a \emph{post-hoc error decomposition} splitting the same signed Hungarian assignment into the $2{,}915$ matched neurons ($>0.95$ dual-cosine) and the $157$ unmatched tail neurons ($5.11\%$; all $3{,}072$ neurons remain included in every primary metric):
for $U$, $\relF$ drops from $24.83\%$ (all $3{,}072$) to \textbf{$7.83\%$} on the $2{,}915$ matched neurons, with the $157$ unmatched neurons accounting for \textbf{$90.35\%$} of total squared error;
for $V$, $\relF$ drops from $72.28\%$ to \textbf{$19.67\%$} (\textbf{$92.99\%$} of squared error from the $157$ unmatched neurons);
and for $b$, $\relF$ drops from $60.46\%$ to \textbf{$10.41\%$} (\textbf{$97.32\%$} of squared error from the $157$ unmatched neurons).
Thus, global Frobenius weight error is overwhelmingly concentrated in the $5.11\%$ unmatched tail rather than uniform degradation across recovered neurons.

\begin{table*}[t]
\caption{Per-layer backbone recovery summary on \texttt{EleutherAI/pythia-14m} (final checkpoint). Attention columns show per-layer median/max across $4$ heads (rounded to 2 decimals; global maxima rounded to three decimals: $4.450\%$ OV, $6.802\%$ 3-pt prob, $1.503\%$ L4 OV). Rollout errors are medians on $256$ single-token inputs ($z_0$ known; $r_\ell = \norm{Px_\ell}_2$). FFN columns pair directional match counts with global signed weight $\relF$ across all $512$ neurons/layer (overall $b$: $60.46\%$, $c$: $49.85\%$).}
\label{tab:perlayer}
\vskip 0.08in
\begin{center}
\begin{small}
\resizebox{\textwidth}{!}{%
\begin{tabular}{@{}lccccccc@{}}
\toprule
\multirow{2}{*}{\textbf{Layer}} & \textbf{OV relF (\%)} & \textbf{Min Zero-Lag} & \textbf{3-Pt Prob (\%)} & \textbf{Free Rollout (\%)} & \textbf{FFN Dir.\ .95 / .99} & \textbf{FFN Weight relF} & \textbf{Sign-Dec.\ Flips} \\
& Med / Max & \textbf{QK cos} & Med / Max & Dir.\ $z$ / Rad.\ $r$ & (/512, signed) & $U$ / $V$ (\%) & (Improved / Flipped) \\
\midrule
L0 & 2.85 / 4.45 & 0.99866 & 3.08 / 3.65 & -- \ (known $z_0$) & 499 (97.5\%) / 397 & 20.96 / 29.49 & 0 / 0 \\
L1 & 1.99 / 3.41 & 0.99970 & 1.36 / 3.48 & 1.86 / 0.13 & 504 (98.4\%) / 502 & 13.19 / 24.44 & 10 / 10 \\
L2 & 2.06 / 4.33 & 0.99961 & 1.40 / 6.80 & 2.88 / 0.18 & 475 (92.8\%) / 440 & 28.52 / 36.46 & 18 / 18 \\
L3 & 1.00 / 1.19 & 0.99991 & 0.77 / 0.97 & 1.87 / 0.31 & 475 (92.8\%) / 474 & 20.37 / 103.09 & 11 / 12 \\
L4 & 1.32 / 1.50 & 0.99976 & 1.17 / 1.18 & 2.51 / 0.16 & 472 (92.2\%) / 458 & 34.01 / 69.79 & 47 / 48 \\
L5 & 1.14 / 1.28 & 0.99849 & 2.37 / 5.97 & 2.99 / 0.19 & 490 (95.7\%) / 486 & 29.26 / 78.74 & 26 / 28 \\
\midrule
\textbf{Overall (L0--L5)} & \textbf{1.37 / 4.45} & \textbf{0.99849} & \textbf{1.18 / 6.80} & \textbf{1.86--2.99 / 0.13--0.31} & \textbf{2,915 (94.9\%) / 2,757} & \textbf{24.83 / 72.28} & \textbf{112 / 116 (+108 net)} \\
\bottomrule
\end{tabular}%
}
\end{small}
\end{center}
\vskip -0.14in
\end{table*}

% Figure 4: Six-Layer FFN Recovery Evolution & Held-Out Functional Fidelity Across Stages

\subsection{Blind Diagnostics and Stage-Wise Resource Budget}
\label{sec:exp_verify}
Because an adversary cannot inspect ground-truth weights during extraction~\citep{tang2026gpt2}, every stage computes ground-truth-free \emph{diagnostics} (which can flag structural failures without certifying exact per-parameter accuracy):
(1)~\emph{Stage~1}: W1 loss drops strictly on split repair ($1.697 \to 0.728$; repaired slot~$3$ activity $1.035$, max $|\rho|=0.227$); at Stage-1 completion, global minimum head activity across all $24$ heads is $0.713$ (slot~$2$, above the $0.05$ dead-head threshold) and global maximum off-diagonal absolute correlation is $0.891$ (slots $\{5,8\}$, below the $0.98$ split threshold);
(2)~\emph{Stage~2}: $16/16$ inputs attain numerical rank $1{,}536/1{,}536$, exact MILP reaches $0$ duality gap across $6$ rank-$127$ clusters ($\kappa \in [4.10, 7.51]$), and the permutation score leads all $719$ alternatives by $0.4926$;
(3)~\emph{Stage~3}: $4{,}352/4{,}352$ tangent GLS-LM solves converge (mean $7.98$ iters) and mean-regression fit RMS drops from $0.010765$ to $0.001542$ (normal-equation residual $2.93\times 10^{-15}$);
(4)~\emph{Stage~4}: training dual-endpoint loss sum reaches $2.092\times 10^{-4}$, and $512$ fresh black-box sequences measure $0.866\%$ residual $\relF$ directly against the oracle.

\begin{table}[t]
\caption{Stage-by-stage query, token, and wall-clock budget on FP16 \texttt{Pythia-14M} (single RTX~5080, peak cgroup RAM $2.88\text{ GiB}$, sampled peak VRAM $4{,}463\text{ MiB} \approx 4.36\text{ GiB}$), alongside published FP32 numbers~\citep{shen2026finite} on different hardware and evaluation regimes for context.}
\label{tab:queries}
\vskip 0.06in
\begin{center}
\begin{small}
\resizebox{\columnwidth}{!}{%
\begin{tabular}{@{}lrrr@{}}
\toprule
\textbf{Stage / Context} & \textbf{Sequences} & \textbf{Tokens} & \textbf{Wall Time} \\
\midrule
Stage 1 (Blind Attn)$^\ast$ & 98,304 & 193,984 & 31.62 min \\
Stage 2A (Clustering) & 10,496 & 167,936 & 4.28 min \\
Stage 2B (Causal Order) & 7,168 & 157,696 & 1.00 min \\
Stage 3 (Tomo + Peel) & 292,672 & 4,617,472 & 4.83 min \\
Stage 4 (Even + Joint) & 0 & 0 & 21.79 min \\
\midrule
\textbf{Total Attack (to Freeze)} & \textbf{408,640} & \textbf{5,137,088} & \textbf{63.62 min} \\
Post-Freeze Eval ($T=16$) & 512 & 8,192 & 0.10 min \\
\textbf{Total Service (incl.\ Eval/Score)} & \textbf{409,152} & \textbf{5,145,280} & \textbf{63.89 min} \\
\midrule
\citet{shen2026finite} (FP32, 4090) & 2,129K & 6,230K & 262--266 min \\
\bottomrule
\end{tabular}%
}
\end{small}
\end{center}
\vskip -0.04in
{\scriptsize $^\ast$Stage~1 comprises $2{,}048/512/64$ context sequences of lengths $16/64/512$ plus $95{,}680$ length-$1$ references. Cross-paper FP32 numbers span different GPUs, query distributions, and accuracy targets.}
\vskip -0.14in
\end{table}

\paragraph{Query and Runtime Budget.}
\cref{tab:queries} summarizes the end-to-end cost.
Attack querying uses $408{,}640$ sequences ($5{,}137{,}088$ tokens, $0.35$ sequences / $4.35$ tokens per stored folded coordinate) and completes to parameter freeze in $63.62\text{ min}$ ($63.89\text{ min}$ total service including post-freeze sampling and offline scoring) on one RTX~5080, with peak cgroup RAM $2.88\text{ GiB}$ and sampled peak VRAM $4{,}463\text{ MiB}$ ($\approx 4.36\text{ GiB}$; periodic sampling may miss transient spikes).
For context, published native-FP32 extraction of the same architecture~\citep{shen2026finite} reported $\approx 2.13\text{M}$ sequences ($6.23\text{M}$ tokens, $5.21\times$ more sequences and $1.21\times$ more tokens) and $262$--$266\text{ min}$ on RTX~4090 under different accuracy criteria and query distributions.

\section{Limitations and Conclusion}
\label{sec:conclusion}

\subsection{Limitations and Scope Boundaries}
\label{sec:limitations}
To define the exact scope of our empirical results, we highlight four limitations:
\begin{enumerate}
\item \textbf{Oracle Interface (\texttt{inputs\_\allowbreak embeds} $\to X_6$).}
Following \citet{shen2026finite}, our oracle accepts arbitrary continuous FP16 embedding tensors and returns pre-Final-LN residuals at every position.
While relevant to split inference, hidden-state endpoints, and embedding APIs, our experiments do not establish recovery from discrete text-only or logit-only interfaces, nor do they evaluate natural-language text, long contexts, or LM-head logits.

\item \textbf{FP16 vs.\ BF16 and Sub-16-Bit Formats.}
Our completed end-to-end result is strictly in IEEE~754 binary16 ($10$ explicit fraction bits, $11$-bit normal significand precision).
We do not have a completed end-to-end BF16 run (an exploratory BF16 run aborted at a Stage-4a FP32 lifting-equivalence guard before joint refinement and held-out evaluation); extending the approach to BF16 ($7$ fraction bits) or FP8 remains open.

\item \textbf{Weight-Magnitude Errors, Unmatched FFN Tail, and Attention Biases.}
Although $2{,}915/3{,}072$ ($94.89\%$) FFN neurons exceed $0.95$ signed dual-cosine and held-out residual error reaches $0.866\%$, $157/3{,}072$ ($5.11\%$) neurons remain below the $0.95$ threshold, and global signed weight errors remain substantial ($U$: $24.83\%$, $V$: $72.28\%$, $b$: $60.46\%$, $c$: $49.85\%$).
Similarly, while zero-lag QK cosines are at least $0.99849$ and 3-point probability median error is $1.180\%$, augmented QK blocks including biases and rotary bands exhibit much larger error ($19.69\%$ median, $90.62\%$ max on L0H3, $10/24$ above $0.99$ cosine), consistent with finite-context slow-RoPE near-symmetries~\citep{shen2026finite} and the exclusion of attention biases from the Stage-4 anchor.
We also note that an independent Stage-2A minimum-distance heuristic ($\min d_0$ to $z_0$) mis-ranked cluster~$2$ (L1) ahead of cluster~$0$ (L0); global Stage-2B causal ordering corrected this mis-ranking in our run.

\item \textbf{Model Scale and Architectural Generality.}
We evaluate end-to-end on the $6$-layer dual-LN parallel-residual \texttt{Pythia-14M} backbone.
Extending zero-carrier half-masking to sequential-residual architectures (e.g., \texttt{GPT-2}, \citealt{radford2019gpt2}, or \texttt{Llama}, where Attention and FFN compose sequentially) and deeper $12$--$24$-layer backbones is left for future work, though our modest host and device footprint ($2.88\text{ GiB}$ RAM, $4{,}463\text{ MiB} \approx 4.36\text{ GiB}$ sampled VRAM) leaves room for scaling.
\end{enumerate}

\subsection{Conclusion}
\label{sec:final_conclusion}
We presented an approximate black-box recovery pipeline for a real pretrained six-layer Transformer backbone (\texttt{EleutherAI/pythia-14m}) queried strictly through an FP16 Flash-SDPA continuous embedding-to-residual interface.
By pairing zero-carrier half-mask probing and asymmetric-scale multi-position tomography with unregularized uniform-linear lifting, normalized ridge Lie-group inversion, blind split-head repair, $m=7$ null-space causal ordering, even--odd GELU lifting, centered $16{,}129\times 512$ Hadamard--Gram sign decoding, and regularized joint refinement, one end-to-end run ($408{,}640$ attack sequences, $63.6\text{ min}$ solve time) recovered exact $6/6$ layer order, $24/24$ head layer assignments ($1.375\%$ median OV error, minimum zero-lag QK cosine $0.99849$), $2{,}915/3{,}072$ ($94.89\%$) signed FFN directions, and $0.866\%$ held-out residual error on random length-$16$ embedding sequences, while transparently documenting remaining weight-magnitude and bias gaps.

\FloatBarrier
\section*{Impact Statement}
This work demonstrates that serving a pretrained multilayer Transformer backbone with FP16 weights, inputs, and outputs does not by itself prevent substantial structural, directional, and functional recovery when an interface accepts arbitrary continuous input embeddings and exposes pre-Final-LN residual representations at all token positions.
Our experiments target a small open-weights model (\texttt{EleutherAI/pythia-14m}) under a high-information embedding-to-residual interface rather than a discrete text-only commercial API, and the recovered parameters exhibit nontrivial magnitude and bias errors despite strong directional and functional agreement.
Nevertheless, the underlying geometric mechanisms---carrier-free coordinate masking, asymmetric-scale multi-position probing, and lifting-based joint refinement---highlight concrete risks for split-inference deployments, hidden-state endpoints, and hardware enclaves that rely on low-precision arithmetic as an implicit defense.
All experiments are conducted locally on publicly released open-weights models, with exact interface assumptions, error breakdowns, and remaining limitations disclosed transparently to inform practical mitigations such as restricting continuous embedding injection, limiting exposed internal states, and monitoring anomalous high-norm half-masked query traffic.

\bibliography{references}
\bibliographystyle{icml2026}

\newpage
\appendix
\onecolumn
\section{Notation and Complete Proofs}
\label{app:proofs}

\begin{table}[h]
\caption{Summary of architectural, geometric, and algorithmic notation used throughout the paper.}
\label{tab:notation}
\vskip 0.06in
\begin{center}
\begin{small}
\begin{tabular}{@{}l >{\raggedright\arraybackslash}p{12.6cm}@{}}
\toprule
\textbf{Symbol} & \textbf{Definition (with \texttt{EleutherAI/pythia-14m} values)} \\
\midrule
$L, d, p$ & Number of layers ($L=6$), hidden width ($d=128$), centered subspace dimension ($p=d-1=127$). \\
$H_\ell, H, r$ & Heads per layer ($H_\ell=4$), total heads ($H=24$), per-head width ($r=32$). \\
$r_{\rm rot}, r_{\rm stat}, B_{\rm rot}, \Theta$ & Partial RoPE width ($r_{\rm rot}=8$, $B_{\rm rot}=4$ complex pairs, $\Theta=(1, 10^{-1}, 10^{-2}, 10^{-3})$), static width ($r_{\rm stat}=24$). \\
$m_\ell, m$ & FFN neurons per layer ($m_\ell=512$), total FFN neurons ($m=3{,}072$, exact GELU). \\
$P, B, \varepsilon$ & Zero-mean projector $P = I_d - \frac{1}{d}\1\1^\top$, orthonormal centered basis $B\in\R^{127\times 128}$ ($B^\top B=P$, $BB^\top=I_{127}$), $\varepsilon = 10^{-5}$. \\
$\LN_\ell^A, \LN_\ell^F$ & Separate Pre-LN affine modules for Attention (\texttt{input\_\allowbreak layernorm}) and FFN (\texttt{post\_\allowbreak attention\_\allowbreak layernorm}), sharing $z(x)$. \\
$h_{\ell,t}, r_{\ell,t}, z_{\ell,t}$ & Centered residual $h_{\ell,t}=Px_{\ell,t}$, Euclidean radius $r_{\ell,t}=\norm{h_{\ell,t}}_2$, and centered RMS-normalized state $z_{\ell,t}=z(x_{\ell,t})$. \\
$M_t, \bar{M}_t, E_t, R$ & Per-token half-mask support ($|M_t|=|\bar{M}_t|=64$), quiet-window row selector $E_t\in\R^{64\times 128}$, carrier scale ($R=256$). \\
$u_t, w_t$ & Raw masked carrier token ($u_t$, unit RMS, uncentered) and its actual centered direction $w_t = \sqrt{d}\,Pu_t/\norm{Pu_t}_2$. \\
$M_h, K^{\rm stat}_h, K^{{\rm re/im},b}_h$ & Folded head-$h$ value-output matrix ($\R^{d\times d}$, $\rank \le 32$) and augmented static / $4$-band rotary QK bilinear kernels. \\
$B_{\rm lin}, A_\ell, \tilde{c}_\ell$ & Uniform-linear Attention bypass ($\sum_h M_h$), even--odd GELU bypass ($\frac{1}{2}V_\ell U_\ell$), and shifted constant ($c_\ell+\frac{1}{2}V_\ell b_\ell$). \\
$U_\ell, V_\ell, b_\ell, c_\ell$ & Folded layer-$\ell$ FFN input rows ($512\times 127$), output columns ($128\times 512$), effective biases, and merged additive constant. \\
\bottomrule
\end{tabular}
\end{small}
\end{center}
\end{table}

\subsection{Proof of Proposition~\ref{prop:gauge} (Dual-LN Folded Representation and Parameter Accounting)}
\label{app:proof_gauge}
\begin{proof}
At layer $\ell$, \texttt{GPT-NeoX} applies two distinct Pre-LayerNorm affine modules $a \in \{A, F\}$ to the same residual $x_{\ell,t} \in \R^d$: $\tilde{x}_{\ell,t}^a = \diag(\gamma_\ell^a) z_{\ell,t} + \beta_\ell^a$, where $z_{\ell,t} = z(x_{\ell,t}) \in \operatorname{im}(P)$.
For any downstream linear map $W^a \tilde{x}_{\ell,t}^a + b^a$, substituting $\tilde{x}_{\ell,t}^a$ yields
\[
W^a \tilde{x}_{\ell,t}^a + b^a = \big(W^a \diag(\gamma_\ell^a) P\big) z_{\ell,t} + \big(W^a \beta_\ell^a + b^a\big) \triangleq \tilde{W}^a z_{\ell,t} + \tilde{b}^a.
\]
Hence $(\gamma_\ell^A, \beta_\ell^A)$ fold losslessly into Attention projections and $(\gamma_\ell^F, \beta_\ell^F)$ fold losslessly into the FFN input projection in exact real arithmetic, with every row of $\tilde{W}^a$ determined solely on $\operatorname{im}(P)$.

For Attention head $h$, the value contribution is
\[
O_{\ell,h} \sum_{i=1}^t p_{\ell,h,ti} (\tilde{V}_{\ell,h} z_{\ell,i} + \tilde{b}^V_{\ell,h})
= M_{\ell,h} \sum_{i=1}^t p_{\ell,h,ti} z_{\ell,i} + O_{\ell,h} \tilde{b}^V_{\ell,h},
\]
where $M_{\ell,h} = O_{\ell,h}\tilde{V}_{\ell,h} \in \R^{d\times d}$ satisfies $\rank(M_{\ell,h}) \le r$ and $M_{\ell,h}\1 = 0$, while the context-independent term $O_{\ell,h}\tilde{b}^V_{\ell,h}$ merges with $b_\ell^{\rm O}$ and $b_\ell^{\rm out}$ into $c_\ell = b_\ell^{\rm O} + b_\ell^{\rm out} + \sum_h O_{\ell,h}\tilde{b}^V_{\ell,h}$ (leaving the bias-free FFN sum $\FFN_\ell^0(\tilde{x}^F) = W_\ell^{\rm out}\sigma(W_\ell^{\rm in}\tilde{x}^F + b_\ell^{\rm in})$ so $b_\ell^{\rm out}$ is never double-counted).
Using relative rotation $\mathcal{R}(\Delta) = R_t^\top R_i$ ($\Delta = t-i$), the attention logit expands in augmented coordinates $[z^\top, 1]^\top$ as
\[
s_{\ell,h,ti} = \frac{1}{\sqrt{r}} \begin{bmatrix} z_{\ell,t} \\ 1 \end{bmatrix}^\top
\left( K^{\rm stat}_{\ell,h} + \sum_{b=1}^{4} \big(\cos(\Delta\theta_b) K^{{\rm re},b}_{\ell,h} + \sin(\Delta\theta_b) K^{{\rm im},b}_{\ell,h}\big) \right)
\begin{bmatrix} z_{\ell,i} \\ 1 \end{bmatrix},
\]
where the last row/column of each augmented kernel encodes folded query/key biases.
Because $\softmax$ is invariant to adding any key-independent shift $f(z_{\ell,t})$, the last column of the static block $K^{\rm stat}_{\ell,h}$ is unidentifiable, whereas rotary key biases vary with lag $\Delta$ through $(\cos(\Delta\theta_b), \sin(\Delta\theta_b))$.
Within each head, $O_h V_h$ is invariant under $\mathrm{GL}(r)$, static $(Q^{\rm stat}_h, K^{\rm stat}_h)$ under $\mathrm{GL}(r_{\rm stat})$, and each 2D rotary block under matched inverse scaling coupled with identical 2D rotation ($\mathbb{C}^\times$); across heads/neurons, discrete permutations $S_{H_\ell}$ and $S_{m_\ell}$ leave the map invariant.

\paragraph{Exact Parameter Accounting for \texttt{EleutherAI/pythia-14m}.}
Each layer $\ell$ contains: two Pre-LN modules ($2\times 2\times 128 = 512$), fused QKV weight+bias ($384\times 128 + 384 = 49{,}536$), Attention output projection ($128\times 128 + 128 = 16{,}512$), FFN up-projection ($512\times 128 + 512 = 66{,}048$), and FFN down-projection ($128\times 512 + 128 = 65{,}664$), totaling $198{,}272$ raw scalars/layer and $6\times 198{,}272 = 1{,}189{,}632$ across six layers.
Our folded student stores $n_{\rm stored} = 394{,}176 + 787{,}195 = 1{,}181{,}371$ coordinates ($394{,}176$ factorized Attention + $787{,}195$ $P$-projected FFN/constants).
Removing one $\1$-parallel mean direction from each of the $384$ $Q/K/V$ rows per layer ($6\times 384 = 2{,}304$) gives $n_{\rm centered} = 1{,}179{,}067$ centered factor coordinates (matching \citealt{shen2026finite}).
In the full-rank stratum, continuous within-head basis symmetries still span $32^2 + 24^2 + 4\times 2 = 1{,}608$ real dimensions per head ($38{,}592$ across $24$ heads), so $n_{\rm centered}$ is a centered factor coordinate count rather than a proven quotient manifold dimension.
\end{proof}

\subsection{Proof of Proposition~\ref{prop:zerocarrier} (Zero-Carrier Parallelization and Mixed-Mask Coverage)}
\label{app:proof_zerocarrier}
\begin{proof}
Fix $(L,d,T)$ and bounded backbone weights, and let $X_0 = R U$ with $\operatorname{supp}(u_t) \subseteq M_t$ and $\inf_t \norm{Pu_t}_2 > 0$.
Note that $u_t$ is not mean-centered, so $Pu_t \neq u_t$ in general; define $w_t = \sqrt{d}\,Pu_t/\norm{Pu_t}_2$.
We show by induction on $\ell \in \{0,\dots,L-1\}$ that $x_{\ell,t} = R u_t + \Delta_{\ell,t}$ with $\norm{\Delta_{\ell,t}}_2 = O(1)$ independent of $R$.
For $\ell=0$, $\Delta_{0,t}=0$.
Assuming $\norm{\Delta_{\ell,t}}_2 \le C_\ell$, apply $P$:
\[
P x_{\ell,t} = R Pu_t + P\Delta_{\ell,t},
\qquad
\frac{1}{d}\norm{Px_{\ell,t}}_2^2 + \varepsilon = \frac{R^2\norm{Pu_t}_2^2}{d}\left(1 + \frac{2 (Pu_t)^\top P\Delta_{\ell,t}}{R\norm{Pu_t}_2^2} + \frac{\norm{P\Delta_{\ell,t}}_2^2 + d\varepsilon}{R^2\norm{Pu_t}_2^2}\right).
\]
Since $\inf_t \norm{Pu_t}_2 > 0$, expanding $(1+\delta)^{-1/2} = 1 - \frac{1}{2}\delta + O(\delta^2)$ gives
\begin{equation}
\label{eq:app_z_exp}
z_{\ell,t} = w_t + \frac{\sqrt{d}}{R\norm{Pu_t}_2}\left(I_d - \frac{1}{d} w_t w_t^\top\right) P\Delta_{\ell,t} + O(R^{-2}) = w_t + O(R^{-1}).
\end{equation}
Because $\norm{z_{\ell,t}}_2 < \sqrt{d}$ uniformly in $R$, all sublayer increments remain $O(1)$, completing the induction.

Evaluating $E_t X_L(RU)_t$ where $E_t u_t = 0$ (since $\operatorname{supp}(u_t) \subseteq M_t$ and $E_t$ selects $\bar{M}_t$), define the folded bias-free FFN sublayer incorporating $\LN_\ell^F$'s affine parameters:
\[
\widetilde{\FFN}_\ell^0(w) \triangleq W_\ell^{\rm out}\,\sigma\!\big(\widetilde{W}_\ell^{\rm in} w + \tilde{b}_\ell^{\rm in}\big),
\qquad
\widetilde{W}_\ell^{\rm in} = W_\ell^{\rm in}\diag(\gamma_\ell^F)P,
\quad
\tilde{b}_\ell^{\rm in} = W_\ell^{\rm in}\beta_\ell^F + b_\ell^{\rm in}.
\]
With merged constants $c_\ell$, summing~\eqref{eq:parallel_res} across layers gives
\[
E_t X_L(RU)_t = E_t \sum_{\ell=0}^{L-1}\Big(\widetilde{\FFN}_\ell^0(w_t) + c_\ell + \sum_{h\in\mathcal{H}_\ell} M_h \sum_{i=1}^t p_{h,ti}(w)\,w_i\Big) + O(R^{-1}).
\]
For the single-token self-reference $R u_t$, $p_{h,11} \equiv 1$, giving
\[
E_t X_L(Ru_t) = E_t \sum_{\ell=0}^{L-1}\Big(\widetilde{\FFN}_\ell^0(w_t) + c_\ell + \sum_{h\in\mathcal{H}_\ell} M_h w_t\Big) + O(R^{-1}).
\]
Subtracting cancels $\widetilde{\FFN}_\ell^0(w_t)$, $c_\ell$, and the explicit self-value term $M_h w_t$ at leading order $O(1)$ (leaving context-dependent FFN coupling in $O(R^{-1})$ and self-logits inside $p_{h,ti}$):
\[
\Delta Y_t = E_t \sum_{h=1}^{H} M_h \Big(\sum_{i=1}^t p_{h,ti}(w) w_i - w_t\Big) + O(R^{-1}) = E_t \sum_{h=1}^{H} M_h \sum_{i<t} p_{h,ti}(w)(w_i - w_t) + O(R^{-1}),
\]
which is~\eqref{eq:parallel_attn_law}.
Finally, why must tokens draw masks independently rather than sharing one mask $M$ per sequence?
Partition $\{1,\dots,128\}$ into four $32$-dim blocks $A,B,C,D$ with shared masks $A\cup B, C\cup D, A\cup C, B\cup D$, and pick $i,j \in A$; the nonzero rank-$1$ matrix $D_0 = (e_i-e_j)(e_i-e_j)^\top$ satisfies $D_0\1=0$ yet vanishes on all four off-diagonal blocks $(D_0)_{\bar{M},M}$.
Independent per-token mask draws couple all coordinate blocks across pairs $(i,t)$.
\end{proof}

\subsection{Proof of Proposition~\ref{prop:tomo} and Real OV Spectrum Audit}
\label{app:proof_tomo}
\begin{proof}
In asymmetric-scale probing, causal masking keeps position $0$'s states $(z_0,\dots,z_5)$ independent of the large carriers at $t\ge 1$, while carrier $t$ enters every layer at $w_t + O(R^{-1})$ by Proposition~\ref{prop:zerocarrier}.
For layer $\ell \ge 1$ and head $h \in \mathcal{H}_\ell$, the attention weight from carrier $t$ onto position $0$ is
\[
p_{t,h}(z_\ell) = \frac{\exp(k_{t,h}^\top z_\ell + \gamma_{t,h})}{\exp(k_{t,h}^\top z_\ell + \gamma_{t,h}) + \sum_{i=1}^t \exp(s_{h,ti})}
= \operatorname{sigmoid}\big(k_{t,h}^\top z_\ell - \lambda_{t,h}\big),
\]
where $k_{t,h}$ incorporates the folded query vector (including query bias), RoPE at lag $\Delta=t$, and $1/\sqrt{r}$, and $\lambda_{t,h} = \log\sum_{i\ge 1} e^{s_{h,ti}} - \gamma_{t,h}$ depends only on carrier-to-carrier logits.
Differentiating $G_{t,h}(z_\ell) = E_t[p_{t,h}(z_\ell)(M_h z_\ell - a_{t,h})]$ (with $a_{t,h}$ the renormalized carrier value mean excluding position $0$) gives~\eqref{eq:tomo_jac}:
\[
D_{z_\ell} G_{t,h}(z_\ell) = E_t\big[p_{t,h} M_h + p_{t,h}(1-p_{t,h})(M_h z_\ell - a_{t,h}) k_{t,h}^\top\big].
\]
(1) If the readout query $u_t$ and lag $\Delta = t$ are held fixed across control sequences using $2$ complementary masks, at most $2$ distinct vectors $k_{t,h}$ occur per head, so $\dim\operatorname{span}\{P k_{t,h}\} \le 2 H_\ell = 8$; on its orthogonal complement in $\operatorname{im}(P)$ (dimension $\ge 119$), the Key-scoring outer product vanishes identically and observability relies solely on $E_t M_h$.
On real \texttt{Pythia-14M}, raw stacked OV condition numbers across L1--L5 are $(396, 809, 1{,}600, 575, 1{,}827)$ and remain $(93, 258, 457, 174, 144)$ on the fixed-query Key null space.
(2) Letting $a^{\rm out}_{t,h} = p_{t,h}(1-p_{t,h}) E_t(M_h z_\ell - a_{t,h})$, the aggregated layer-$\ell$ Key-channel Jacobian is $J_{K,t} = \sum_{h\in\mathcal{H}_\ell} a^{\rm out}_{t,h} k_{t,h}^\top$.
If $\operatorname{span}\{P k_{t,h}\} \subsetneq \operatorname{im}(P)$, any nonzero $v \in \operatorname{im}(P) \cap (\operatorname{span}\{P k_{t,h}\})^\perp$ satisfies $J_{K,t} v = 0$ identically for all $t$, so $\operatorname{span}\{P k_{t,h}\} = \operatorname{im}(P)$ is strictly necessary for full column rank of $\{J_{K,t}\}$ on $\operatorname{im}(P)$.
However, spanning $\operatorname{im}(P)$ is not sufficient on its own: even when every $a^{\rm out}_{t,h} \neq 0$, cross-head cancellation (e.g., $k_{t,1} = k_{t,2}$ with $a^{\rm out}_{t,1} = -a^{\rm out}_{t,2}$) can annihilate the aggregated contribution.
Empirically, all four multi-position proxy designs on \texttt{Pythia-14M} achieved full numerical rank $127$ of the stacked Key-scoring vector matrix across all five layers.
\end{proof}

\subsection{Proof of Proposition~\ref{prop:collapse} (Strict Blockwise Local Minimum at the Zero Head)}
\label{app:proof_collapse}
\begin{proof}
Fix $B_{\rm lin}$ and all heads $k \neq h$ in the zero-bias lifted model~\eqref{eq:unif_lift}, with uniformly bounded unit directions $w_i$.
Scale head $h$'s four factors by $t \ge 0$: $(Q_h, K_h, O_h, V_h) \mapsto t(Q_h, K_h, O_h, V_h)$.
Then logits scale as $s_{h,ti}(t) = t^2 s_{h,ti}(1)$, so around $t=0$, $p_{h,ti}(t) = \frac{1}{t_{\rm pos}} + O(t^2)$ and $\mu_{h,t}(t) - \bar{w}_t = O(t^2)$ uniformly over bounded inputs, while $M_h(t) = t^2 M_h(1)$.
Hence head $h$'s output is $E_t M_h(t)(\mu_{h,t}(t)-\bar{w}_t) = O(t^4)$, and any smooth data loss $\mathcal{L}_{\rm data}$ satisfies $\mathcal{L}_{\rm data}(t) - \mathcal{L}_{\rm data}(0) = O(t^4)$.
Meanwhile, any strictly positive quadratic penalty on all four factors satisfies
\[
\mathcal{R}(t) - \mathcal{R}(0) = \mu\, t^2 \big(\norm{Q_h}_F^2 + \norm{K_h}_F^2 + \norm{O_h}_F^2 + \norm{V_h}_F^2\big) = c_h \mu t^2 > 0
\]
for any nonzero direction of the four factors.
Thus $\mathcal{L}_{\rm data}(t) + \mathcal{R}(t) > \mathcal{L}_{\rm data}(0) + \mathcal{R}(0)$ for all sufficiently small $t > 0$, proving that the zero head is a strict blockwise local minimum whenever $\mu > 0$.
\end{proof}

\subsection{Normalized Ridge Lie-Group Inversion and Conservation}
\label{app:proof_lie}
Near uniform attention ($p_{h,ti} \approx \frac{1}{t} + \frac{1}{t}(s_{h,ti} - \bar{s}_{h,t})$), the non-uniform term in~\eqref{eq:unif_lift} is bilinear in $(M_h, K^{\rm QK}_h)$:
\[
M_h(\mu_{h,t} - \bar{w}_t) \approx \frac{1}{t} \sum_{i=1}^t (M_h w_i)\big(s_{h,ti} - \bar{s}_{h,t}\big),
\]
so $(M_h, K^{\rm QK}_h) \mapsto (s_h M_h, s_h^{-1} K^{\rm QK}_h)$ is a first-order symmetry (though not exact for nonlinear softmax, since $s\tanh(a/(2s)) \neq \tanh(a/2)$ for binary logit gap $a$).
Inverting $B_{\rm lin} \approx \sum_h \alpha_h \hat{M}_h$ via unit-Frobenius-normalized columns $\tilde{M}_h = \hat{M}_h/\max(\norm{\hat{M}_h}_F, 10^{-12})$ and ridge $\lambda = 10^{-6}$, then applying sign-preserving magnitude clamping $\hat{\alpha}_h = \operatorname{sign}_{\ge 0}(t_h)\operatorname{clip}_{[0.01,100]}(|t_h|)$, gives~\eqref{eq:lie_decode} (note that positive ridge shrinks exact solutions by $(1+\lambda)^{-1}$ even on orthogonal columns).
Applying $(M_h, K_h^{\rm QK}) \leftarrow (\hat{\alpha}_h \hat{M}_h, \hat{\alpha}_h^{-1} \hat{K}_h^{\rm QK})$ conserves all bilinear products algebraically; in the unified run ($\kappa(\tilde{G}) = 21.91$, bypass relative residual $5.080\% \to 2.516\%$, $0$ clamped, $0$ sign flips), max decode conservation errors were $4.75\times 10^{-15}$ (OV), $4.25\times 10^{-16}$ (QK), and $3.97\times 10^{-16}$ (norm product), and separate synthetic checks verified static and 4-band rotary tensor conservation to $\le 4.22\times 10^{-16}$.

\subsection{Blind Split-Head Merging and Residual-Bypass Completion}
\label{app:proof_split}
If two active slots $(a,i)$ have high centered attention-map correlation ($|\rho_{ai}| > 0.98$), their centered shifts are approximately proportional ($\mu_i - \bar{w} \approx c_{ai}(\mu_a - \bar{w})$ with least-squares coefficient $c_{ai} = H_{ai}/H_{aa}$, not necessarily $+1$---in particular negative correlations cannot be summed directly).
Combining $\hat{M}_{\rm rep} \leftarrow \operatorname{SVD}_{32}(\hat{M}_a + c_{ai}\hat{M}_i)$ (with inactive-slot subtraction) merges the collinear pair onto representative $a$ (on real \texttt{Pythia-14M}, slot~$3$ onto slot~$10$ had $\rho=0.999715$, OV cosine $-0.8733$, weight $c = 0.997431$, and rank-$32$ tail energy $0.0222\%$), releasing slot~$i$.
We then estimate the missing OV matrix from the bypass residual $R_{\rm lin} = B_{\rm lin} - \sum_{h\in\mathcal{A}} \alpha_h \hat{M}_h$ over a fixed budget of $40$ alternating ridge-Gram / rank-$32$ SVD rounds.
Note that general convergence is not guaranteed unconditionally (e.g., if a known direction $D$ with $\rank(D)\le 32$ satisfies $B_{\rm lin} = tD$, any $\alpha$ gives an equally valid residual $(t-\alpha)D$); on separate synthetic matrix checks, $40$ rounds reached $4.07\times 10^{-15}$ unregularized and $5.62\times 10^{-6}$ with production ridge $\lambda=10^{-6}$.

\subsection{Centered $16{,}129\times 512$ Hadamard--Gram Sign Decoding}
\label{app:proof_sign}
Using $B \in \R^{127\times 128}$ ($B^\top B = P$, $BB^\top = I_{127}$), $x = Bz \in \R^{127}$, and $\GELU(t) = \frac{t}{2} + \psi(t)$,
\[
V_\ell \sigma(U_\ell x + b_\ell) + c_\ell = V_\ell \psi(U_\ell x + b_\ell) + (\tfrac{1}{2}V_\ell U_\ell)x + (c_\ell + \tfrac{1}{2}V_\ell b_\ell),
\]
establishing~\eqref{eq:ffn_lifted}.
On the centered output subspace $V_{c,\ell} = BV_\ell \in \R^{127\times 512}$ and $A_{c,\ell} = BA_\ell \in \R^{127\times 127}$, minimizing $\norm{\frac{1}{2}\sum_j s_j v_{c,j} u_j^\top - A_{c,\ell}}_F^2 + \lambda_\ell \norm{s}_2^2$ over $s \in \R^{512}$ is a $16{,}129\times 512$ ($127^2\times 512$) linear ridge regression.
By $\langle \frac{1}{2} v_{c,j} u_j^\top, \frac{1}{2} v_{c,k} u_k^\top \rangle_F = \frac{1}{4}(v_{c,j}^\top v_{c,k})(u_j^\top u_k)$ and $\langle \frac{1}{2} v_{c,j} u_j^\top, A_{c,\ell} \rangle_F = \frac{1}{2} v_{c,j}^\top A_{c,\ell} u_j$, its normal equations collapse identically to the $512\times 512$ Hadamard--Gram system~\eqref{eq:hadamard_sign}.
Taking $\hat{s}_{\ell,j} = \operatorname{sign}_{\ge 0}(s_{\ell,j})$ is a heuristic rounding step (post-decode centered bypass relative residuals were $35.78\%, 28.36\%, 36.87\%, 31.56\%, 49.09\%, 21.34\%$ across L0--L5).

\subsection{Formal Algorithmic Definitions}
\label{app:defs}
To make every pipeline stage self-contained and reproducible, we collect the exact definitions implemented across Stages~1--4:
\begin{enumerate}
\item \textbf{Stage-1 Head Activity $\eta_h$ and Inactive Weight $\beta_h$:} Over all quiet-window readout positions ($t \ge 2$) across the three Stage-1 sequence lengths ($T \in \{16,64,512\}$), let $A_{h,n,t} = E_{n,t} M_h(\bar{w}_{n,t} - w_{n,t})$ denote head $h$'s uniform-attention baseline shift and $E^{\rm act}_{h,n,t} = E_{n,t} M_h(\mu_{h,n,t} - w_{n,t})$ its actual predicted shift. Then
\[
\eta_h \triangleq \frac{\sqrt{\sum_{n,t}\norm{E^{\rm act}_{h,n,t}}_2^2}}{\sqrt{\sum_{n,t}\norm{A_{h,n,t}}_2^2} + 10^{-12}},
\qquad
\beta_h \triangleq \frac{\sum_{n,t}\langle A_{h,n,t},\, A_{h,n,t} - E^{\rm act}_{h,n,t}\rangle}{\max\!\big(\sum_{n,t}\norm{A_{h,n,t}}_2^2,\, 10^{-24}\big)}.
\]
\item \textbf{Centered Probability Gram $H_{ai}$ and Correlation $\rho_{ai}$:} Let $p^{\rm unif}_{t,j} = \frac{1}{t}\1_{j\le t}$ be causal uniform attention and $\Delta p_{h,n,t} = p_{h,n,t} - p^{\rm unif}_t$. Averaging per-length Grams equally across $L \in \{16,64,512\}$ (with $N_L$ sequences each) defines
\[
H_{ai} \triangleq \frac{1}{3}\sum_{L\in\{16,64,512\}} \frac{1}{N_L(L-1)}\sum_{n=1}^{N_L}\sum_{t=2}^{L} \langle \Delta p_{a,n,t},\, \Delta p_{i,n,t}\rangle,
\qquad
\rho_{ai} \triangleq \frac{H_{ai}}{\sqrt{\max(H_{aa}H_{ii},\, 10^{-30})}}.
\]
\item \textbf{Stage-2B Causal Response Matrix $C_{v\to u}$:} Across the $8$ target inputs $x^{(k)}$, let $\hat{z}^{(k)}_{0,u}, \hat{z}^{(k)}_{v,u} \in \R^{127}$ (norm $\sqrt{128}$) be cluster $u$'s fitted states before and after the $m=7$ knock-in prefix targeting cluster $v$. Then
\[
C_{v\to u} \triangleq \operatorname{median}_{k=1,\dots,8} \frac{\norm{\hat{z}^{(k)}_{v,u} - \hat{z}^{(k)}_{0,u}}_2}{\sqrt{128}}.
\]
\item \textbf{Stage-3 Peeling Objectives $\mathcal{L}_{\rm angle}$, $\mathcal{L}_{\rm proj}$, and $\mathcal{R}_{\rm reg}$:} For layer $\ell \in \{0,\dots,4\}$ on $N=4{,}096$ single-token inputs, work in the $127$-dim centered basis $B \in \R^{127\times 128}$ ($B^\top B=P$, $BB^\top=I_{127}$) by defining the local-coordinate matrices
\[
V_\ell^{\rm loc} \triangleq V_\ell^\top B^\top \in \R^{512\times 127},
\qquad
M_\ell^{\rm loc} \triangleq B\Big(\sum_{h\in\mathcal{H}_\ell} M_h\Big)^\top B^\top \in \R^{127\times 127},
\qquad
c_\ell^{\rm loc} \triangleq B c_\ell \in \R^{127},
\]
with row $j$ of $U_\ell \in \R^{512\times 127}$ denoted $u_{\ell,j}^\top$ and row $j$ of $V_\ell^{\rm loc}$ denoted $(v_{\ell,j}^{\rm loc})^\top$.
Given incoming centered residuals $H_\ell^{\rm in} \in \R^{N\times 127}$ and normalized states $Z_\ell \in \R^{N\times 127}$, the pre-FFN residuals and predicted next-layer residuals are
\[
H_\ell = H_\ell^{\rm in} + Z_\ell M_\ell^{\rm loc} \in \R^{N\times 127},
\qquad
\widehat{H}_{\ell+1} = H_\ell + \GELU\!\big(Z_\ell U_\ell^\top + \1 b_\ell^\top\big)V_\ell^{\rm loc} + \1 (c_\ell^{\rm loc})^\top \in \R^{N\times 127}.
\]
Writing $\hat{h}_{\ell+1}(n) \in \R^{127}$ for row $n$ of $\widehat{H}_{\ell+1}$ (transposed) and $d_{\ell+1,n} \in \mathbb{S}^{126}$ for row $n$ of the unit tomography direction matrix $D_{\ell+1} \in \R^{N\times 127}$, the angular loss is
\[
\mathcal{L}_{\rm angle} = \frac{1}{N}\sum_{n=1}^{N}\left(1 - \frac{d_{\ell+1,n}^\top \hat{h}_{\ell+1}(n)}{\sqrt{\norm{\hat{h}_{\ell+1}(n)}_2^2 + 10^{-12}}}\right).
\]
For the projection loss, let $L \in \R^{N\times 128}$ be the reduced-QR orthonormal basis of $[\1, Z_\ell]$, $Q(Y) = Y - LL^\top Y$, and $K = I_N - (LL^\top)\odot(D_{\ell+1}D_{\ell+1}^\top) \in \R^{N\times N}$. Assuming $[\1, Z_\ell]$ has full column rank, $K \succ 0$ (nonsingular), and $\norm{R_\ell}_F > 0$, the orthogonal projector onto the complement of the affine + unknown-radius subspace $\{[\1, Z_\ell]C + \diag(r)D_{\ell+1}\}$ is
\[
\mathcal{P}_\ell(Y) = Q(Y) - Q\!\Big(\diag\!\big(K^{-1}\diag(D_{\ell+1}Q(Y)^\top)\big) D_{\ell+1}\Big),
\qquad
R_\ell \triangleq -\mathcal{P}_\ell(H_\ell).
\]
In our unified run across L0--L4, $K$ remained strictly well-conditioned (estimated $1$-norm condition numbers $67.17$--$225.21$) with inverse-verification residuals $\le 3.21\times 10^{-15}$ (all $< 3.22\times 10^{-15}$).
With even GELU part $\Psi(s) = \frac{s}{2}\operatorname{erf}(s/\sqrt{2})$, Stage~3 minimizes $\mathcal{L}_{\rm angle} + \gamma\mathcal{L}_{\rm proj} + \mu\mathcal{R}_{\rm reg}$ ($\gamma=0.01$), where
\[
\mathcal{L}_{\rm proj} = \frac{\norm{\mathcal{P}_\ell\!\big(\Psi(Z_\ell U_\ell^\top + \1 b_\ell^\top)V_\ell^{\rm loc}\big) - R_\ell}_F^2}{2\norm{R_\ell}_F^2},
\]
and $\mathcal{R}_{\rm reg}$ is $\frac{\norm{V_\ell^{\rm loc}}_F^2}{2\norm{R_\ell}_F^2}$ ($\mu_V=0.05$) during AdamW warmup and $\frac{\sum_{j=1}^{512}\norm{u_{\ell,j}}_2^2\norm{v_{\ell,j}^{\rm loc}}_2^2}{2\norm{R_\ell}_F^2}$ ($\mu_p=0.02$) during L-BFGS (using mini-batch Jacobian contributions with the full $4{,}096$-row projection residual). Layer L5 minimizes mean squared centered residual error $\frac{1}{N}\sum_{n=1}^{N} \norm{\hat{h}_6(n) - h_6^*(n)}_2^2$.
\item \textbf{Stage-4 Bilinear Attention Anchor $\mathcal{L}_{\rm prior}$:} For each head $h \in \{1,\dots,24\}$ with centered unbiased factors (excluding all $40$ bias coordinates per head, $960$ total), let $M_h = O_h V_h$, $S_h = (Q_h^{\rm stat})^\top K_h^{\rm stat}$, and $R_h = [K_h^{{\rm re},1..4}, K_h^{{\rm im},1..4}]$, anchored to Stage-1 values $(M_h^{(0)}, S_h^{(0)}, R_h^{(0)})$:
\[
\mathcal{L}_{\rm prior} = \frac{1}{24}\sum_{h=1}^{24}\left(\frac{\norm{M_h - M_h^{(0)}}_F^2}{\norm{M_h^{(0)}}_F^2} + \frac{\norm{S_h - S_h^{(0)}}_F^2 + \norm{R_h - R_h^{(0)}}_F^2}{\norm{S_h^{(0)}}_F^2 + \norm{R_h^{(0)}}_F^2}\right).
\]
\item \textbf{Residual Radius $r_\ell$:} Throughout peeling and rollout evaluation, $r_\ell \triangleq \norm{h_\ell}_2 = \norm{Px_\ell}_2$ denotes the Euclidean $L_2$ norm of the centered residual (not the RMS radius $\norm{Px_\ell}_2/\sqrt{d}$).
\end{enumerate}

\section{Detailed Experimental Tables and Implementation Details}
\label{app:tables}

For reproducibility against implementation checkpoint naming, paper stages \textbf{Stage~3}, \textbf{Stage~4c}, and \textbf{Final} correspond to checkpoints \texttt{Stage2}, \texttt{Stage3A}, and \texttt{Stage3B}, respectively.

\begin{table}[h]
\caption{Complete 24-head Attention recovery on FP16 \texttt{EleutherAI/pythia-14m}. Arrows denote Stage-2 ordered blind initialization $\to$ final joint-refinement value. Global signed OV matching assigns all $24/24$ heads to their exact layers; augmented QK includes biases and all four rotary bands.}
\label{tab:all24heads}
\vskip 0.05in
\begin{center}
\begin{small}
\resizebox{\textwidth}{!}{%
\begin{tabular}{@{}lrrrrrr@{}}
\toprule
\textbf{Head} & \textbf{OV relF (\%)} & \textbf{Zero-Lag QK cos} & \textbf{QK relF (\%)} & \textbf{Aug.\ QK cos} & \textbf{Aug.\ QK relF (\%)} & \textbf{3-Pt Prob relF (\%)} \\
\midrule
L0H0 & 2.02 $\to$ 1.91 & 0.99986 $\to$ 0.99985 & 1.68 $\to$ 1.76 & 0.8843 $\to$ 0.8841 & 59.59 $\to$ 59.50 & 2.36 $\to$ 2.40 \\
L0H1 & 4.02 $\to$ 3.79 & 0.99868 $\to$ 0.99866 & 5.13 $\to$ 5.18 & 0.8903 $\to$ 0.8903 & 45.56 $\to$ 45.55 & 3.58 $\to$ 3.65 \\
L0H2 & 1.56 $\to$ 1.42 & 0.99991 $\to$ 0.99988 & 1.31 $\to$ 1.52 & 0.9853 $\to$ 0.9853 & 20.63 $\to$ 20.65 & 3.50 $\to$ 3.53 \\
L0H3 & 4.58 $\to$ 4.45 & 0.99940 $\to$ 0.99943 & 3.45 $\to$ 3.38 & 0.4321 $\to$ 0.4321 & 90.61 $\to$ 90.62 & 2.57 $\to$ 2.64 \\
\midrule
L1H0 & 1.37 $\to$ 1.39 & 0.99997 $\to$ 0.99995 & 0.73 $\to$ 1.02 & 0.9629 $\to$ 0.9630 & 26.99 $\to$ 26.94 & 0.67 $\to$ 0.74 \\
L1H1 & 1.76 $\to$ 1.64 & 0.99996 $\to$ 0.99992 & 0.93 $\to$ 1.29 & 0.9733 $\to$ 0.9733 & 23.01 $\to$ 23.02 & 0.81 $\to$ 1.06 \\
L1H2 & 2.46 $\to$ 2.35 & 0.99982 $\to$ 0.99981 & 1.90 $\to$ 1.95 & 0.9213 $\to$ 0.9213 & 40.45 $\to$ 40.48 & 1.56 $\to$ 1.66 \\
L1H3 & 3.60 $\to$ 3.41 & 0.99967 $\to$ 0.99970 & 2.56 $\to$ 2.45 & 0.8925 $\to$ 0.8924 & 50.45 $\to$ 50.46 & 3.41 $\to$ 3.48 \\
\midrule
L2H0 & 4.65 $\to$ 4.33 & 0.99976 $\to$ 0.99978 & 2.21 $\to$ 2.10 & 0.7426 $\to$ 0.7425 & 67.85 $\to$ 67.88 & 6.57 $\to$ 6.80 \\
L2H1 & 1.77 $\to$ 1.86 & 0.99959 $\to$ 0.99961 & 2.86 $\to$ 2.80 & 0.9586 $\to$ 0.9587 & 30.29 $\to$ 30.30 & 1.05 $\to$ 1.09 \\
L2H2 & 0.98 $\to$ 1.25 & 0.99985 $\to$ 0.99983 & 1.70 $\to$ 1.83 & 0.9805 $\to$ 0.9805 & 19.69 $\to$ 19.69 & 0.45 $\to$ 0.53 \\
L2H3 & 2.50 $\to$ 2.27 & 0.99986 $\to$ 0.99982 & 1.68 $\to$ 1.92 & 0.9778 $\to$ 0.9778 & 21.12 $\to$ 21.16 & 1.54 $\to$ 1.71 \\
\midrule
L3H0 & 0.53 $\to$ 0.88 & 1.00000 $\to$ 0.99996 & 0.32 $\to$ 0.94 & 0.9980 $\to$ 0.9979 &  6.40 $\to$  6.43 & 0.29 $\to$ 0.71 \\
L3H1 & 0.53 $\to$ 0.89 & 0.99999 $\to$ 0.99994 & 0.39 $\to$ 1.10 & 0.9999 $\to$ 0.9999 &  1.41 $\to$  1.65 & 0.36 $\to$ 0.83 \\
L3H2 & 0.54 $\to$ 1.19 & 0.99999 $\to$ 0.99991 & 0.49 $\to$ 1.33 & 0.9933 $\to$ 0.9933 & 11.97 $\to$ 12.02 & 0.34 $\to$ 0.55 \\
L3H3 & 0.62 $\to$ 1.11 & 0.99998 $\to$ 0.99993 & 0.63 $\to$ 1.21 & 0.9998 $\to$ 0.9998 &  1.99 $\to$  2.23 & 0.52 $\to$ 0.97 \\
\midrule
L4H0 & 0.84 $\to$ 1.28 & 0.99991 $\to$ 0.99984 & 1.35 $\to$ 1.80 & 0.9958 $\to$ 0.9958 &  9.18 $\to$  9.21 & 0.88 $\to$ 1.18 \\
L4H1 & 1.24 $\to$ 1.36 & 0.99995 $\to$ 0.99985 & 0.96 $\to$ 1.73 & 0.9909 $\to$ 0.9909 & 13.57 $\to$ 13.57 & 0.66 $\to$ 1.06 \\
L4H2 & 0.75 $\to$ 1.28 & 0.99997 $\to$ 0.99984 & 0.77 $\to$ 1.78 & 0.9966 $\to$ 0.9966 &  8.26 $\to$  8.29 & 0.53 $\to$ 1.16 \\
L4H3 & 1.41 $\to$ 1.50 & 0.99995 $\to$ 0.99976 & 1.02 $\to$ 2.21 & 0.9911 $\to$ 0.9913 & 19.70 $\to$ 19.69 & 0.78 $\to$ 1.18 \\
\midrule
L5H0 & 0.83 $\to$ 1.28 & 0.99999 $\to$ 0.99983 & 0.45 $\to$ 1.86 & 0.9997 $\to$ 0.9997 &  2.42 $\to$  2.42 & 0.27 $\to$ 0.94 \\
L5H1 & 0.97 $\to$ 1.16 & 0.99999 $\to$ 0.99982 & 0.55 $\to$ 1.89 & 0.9975 $\to$ 0.9975 &  7.04 $\to$  7.08 & 0.53 $\to$ 1.22 \\
L5H2 & 1.15 $\to$ 1.08 & 0.99954 $\to$ 0.99947 & 3.67 $\to$ 3.95 & 0.9866 $\to$ 0.9865 & 17.12 $\to$ 17.13 & 3.17 $\to$ 3.52 \\
L5H3 & 1.30 $\to$ 1.12 & 0.99859 $\to$ 0.99849 & 10.62 $\to$ 10.20 & 0.9830 $\to$ 0.9831 & 19.47 $\to$ 19.38 & 5.96 $\to$ 5.97 \\
\midrule
\textbf{Med / Max} & \textbf{1.33/4.65 $\to$ 1.37/4.45} & \textbf{Min: 0.99859 $\to$ 0.99849} & -- & \textbf{10/24 $>0.99$} & \textbf{19.70/90.61 $\to$ 19.69/90.62} & \textbf{0.84/6.57 $\to$ 1.18/6.80} \\
\bottomrule
\end{tabular}%
}
\end{small}
\end{center}
\end{table}

\begin{table}[h]
\caption{Per-layer four-tier FFN directional recovery ($0.90 / 0.95 / 0.99 / 0.999$ dual-cosine, full $V_\ell$) and global signed parameter relative errors on the final checkpoint (top), plus stage-to-stage signed neuron retention, addition, and loss across all six layers (bottom).}
\label{tab:ffn_detailed}
\vskip 0.05in
\begin{center}
\begin{small}
\resizebox{\textwidth}{!}{%
\begin{tabular}{@{}lccccccc@{}}
\toprule
\textbf{Layer (Final)} & \textbf{Signed .90/.95/.99/.999} & \textbf{Unsigned .90/.95/.99/.999} & \textbf{$U$ relF} & \textbf{$V$ relF} & \textbf{$b$ relF} & \textbf{$c$ relF} & \textbf{Med.\ $\|u\|/\|u_*\|$} \\
\midrule
L0 & 500 / 499 / 397 / 20  & 500 / 499 / 397 / 20  & 20.96\% &  29.49\% & 24.33\% &  7.81\% & 0.927 \\
L1 & 504 / 504 / 502 / 36  & 504 / 504 / 502 / 36  & 13.19\% &  24.44\% & 12.50\% & 46.39\% & 0.988 \\
L2 & 480 / 475 / 440 / 5   & 483 / 478 / 440 / 5   & 28.52\% &  36.46\% & 33.40\% & 21.59\% & 0.940 \\
L3 & 477 / 475 / 474 / 220 & 478 / 476 / 474 / 220 & 20.37\% & 103.09\% & 70.58\% & 25.39\% & 0.998 \\
L4 & 473 / 472 / 458 / 62  & 481 / 479 / 458 / 62  & 34.01\% &  69.79\% & 51.96\% & 50.05\% & 0.989 \\
L5 & 490 / 490 / 486 / 194 & 495 / 494 / 489 / 194 & 29.26\% &  78.74\% & 88.76\% & 84.59\% & 0.994 \\
\midrule
\textbf{Total (Final)} & \textbf{2,924 / 2,915 / 2,757 / 537} & \textbf{2,941 / 2,930 / 2,760 / 537} & \textbf{24.83\%} & \textbf{72.28\%} & \textbf{60.46\%} & \textbf{49.85\%} & -- \\
\bottomrule
\end{tabular}%
}
\end{small}
\end{center}
\vskip 0.06in
\begin{center}
\begin{small}
\resizebox{\textwidth}{!}{%
\begin{tabular}{@{}lccccccc@{}}
\toprule
\textbf{Stage Transition (Retained / Added / Lost)} & \textbf{L0} & \textbf{L1} & \textbf{L2} & \textbf{L3} & \textbf{L4} & \textbf{L5} & \textbf{Total} \\
\midrule
Stage 3 (Peel) $\to$ Stage 4a (Even Lift) & 324 / 115 / 2 & 435 / 56 / 0 & 12 / 391 / 0 & 370 / 82 / 0 & 13 / 326 / 0 & 78 / 375 / 0 & 1,232 / +1,345 / 2 \\
Stage 4a (Even Lift) $\to$ Stage 4b (Sign Dec.) & 439 / 0 / 0 & 491 / 10 / 0 & 403 / 18 / 0 & 451 / 11 / 1 & 338 / 47 / 1 & 451 / 26 / 2 & 2,573 / +112 / 4 \\
Stage 4b (Sign Dec.) $\to$ Stage 4c (Std.\ GELU) & 439 / 60 / 0 & 501 / 2 / 0 & 421 / 51 / 0 & 462 / 12 / 0 & 385 / 85 / 0 & 477 / 12 / 0 & 2,685 / +222 / 0 \\
\midrule
Stage 3 (Peel) $\to$ Stage 4c (Std.\ GELU) & 326 / 173 / 0 & 435 / 68 / 0 & 12 / 460 / 0 & 370 / 104 / 0 & 13 / 457 / 0 & 78 / 411 / 0 & 1,234 / +1,673 / \textbf{0} \\
\textbf{Stage 4c (Std.\ GELU) $\to$ Final (Joint Ref.)} & \textbf{499 / 0 / 0} & \textbf{503 / 1 / 0} & \textbf{472 / 3 / 0} & \textbf{474 / 1 / 0} & \textbf{470 / 2 / 0} & \textbf{489 / 1 / 0} & \textbf{2,907 / +8 / 0} \\
\bottomrule
\end{tabular}%
}
\end{small}
\end{center}
\end{table}

\begin{table}[h]
\caption{Single-token free-rollout median relative $L_2$ errors (\%) across layers 1--5 on $256$ inputs excluded from FFN training (queried during Stage-3 tomography; distinct from the $512$ post-freeze held-out evaluation sequences).}
\label{tab:rollout}
\vskip 0.05in
\begin{center}
\begin{small}
\resizebox{\textwidth}{!}{%
\begin{tabular}{@{}llrrrrr@{}}
\toprule
\textbf{Pipeline Stage} & \textbf{Quantity} & \textbf{Layer 1} & \textbf{Layer 2} & \textbf{Layer 3} & \textbf{Layer 4} & \textbf{Layer 5} \\
\midrule
Blind Tomography (Stage 3) & Direction $z$ & 3.128\% & 4.833\% & 1.284\% & 3.362\% & 4.875\% \\
Peeling (Stage 3) & $h$ / $z$ / $r$ & 3.35 / 3.26 / 0.69 & 5.90 / 5.75 / 1.09 & 6.49 / 6.21 / 1.36 & 8.21 / 8.12 / 0.81 & 11.98 / 11.83 / 2.74 \\
Even Lift (Stage 4a) & $h$ / $z$ / $r$ & 3.98 / 3.96 / 0.24 & 4.93 / 4.86 / 0.35 & 2.88 / 2.86 / 0.23 & 3.52 / 3.46 / 0.23 & 4.16 / 4.14 / 0.31 \\
Sign Decoded (Stage 4b) & $h$ / $z$ / $r$ & 3.87 / 3.82 / 0.25 & 5.47 / 5.44 / 0.33 & 7.25 / 7.06 / 0.54 & 9.62 / 9.56 / 1.07 & 13.43 / 12.90 / 1.90 \\
Std.\ GELU (Stage 4c) & $h$ / $z$ / $r$ & 1.96 / 1.96 / 0.13 & 2.92 / 2.92 / 0.18 & 1.90 / 1.86 / 0.30 & 2.52 / 2.48 / 0.17 & 3.04 / 3.02 / 0.20 \\
\textbf{Final (Joint Ref.)} & \textbf{$h$ / $z$ / $r$} & \textbf{1.86 / 1.86 / 0.13} & \textbf{2.89 / 2.88 / 0.18} & \textbf{1.94 / 1.87 / 0.31} & \textbf{2.54 / 2.51 / 0.16} & \textbf{3.00 / 2.99 / 0.19} \\
\bottomrule
\end{tabular}%
}
\end{small}
\end{center}
\end{table}

\subsection{Implementation, Optimization, and Auxiliary Control Details}
\label{app:impl}

\paragraph{Optimization, Whitening, and Solver Hyperparameters.}
Every AdamW segment runs with \texttt{fused=False}, \texttt{foreach=False}, and zero weight decay ($\mu=0$ in Stage~1).
In Stage~1 ($98{,}304$ queries: $2{,}048/512/64$ context sequences of lengths $16/64/512$ plus $95{,}680$ length-$1$ references), raw lifted optimization runs $150$ warmup epochs plus $2{,}000$ L-BFGS steps (loss $3.18\times 10^{-4} \to 1.73\times 10^{-4}$), followed by $2{,}500$ W1-whitened L-BFGS steps ($0.975 \to 0.763$); split-head repair on released slot~$3$ runs $6{,}400$ AdamW + $400$ L-BFGS steps ($\sigma_{\rm init}=0.04$, W1 loss $0.844 \to 0.728$); and Passes~3A/3B each run $6{,}400$ AdamW + $1{,}500$ L-BFGS steps under whiteners W2 and W3.
Stage-1 black-box whiteners W1, W2, and W3 are estimated solely from residual covariances across the four mask partitions ($\approx 23.9\text{K}$ samples/mask), with regularized condition numbers $(51.2$--$67.7)$ for W1, $(100.1$--$128.6)$ for W2, and $(223.7$--$323.3)$ for W3.
In Stage~3, FFN covariance-whitened peeling runs $9{,}600$ AdamW + $600$ L-BFGS steps per layer ($\kappa_{\rm cov}\in [1.98, 59.06]$), using angular+projection loss ($\gamma=0.01$, V-ridge warmup $\mu_V=0.05$, product refinement $\mu_p=0.02$) on L0--L4 and centered endpoint MSE on L5.
In Stage~4, even-lifted and standard-GELU refinement each run $28{,}800$ AdamW steps (LR $3\times 10^{-4} \to 5\times 10^{-6}$, hidden-state weight annealed $0.5 \to 0$ over $600$ epochs) plus $2{,}000$ L-BFGS steps; final regularized joint refinement ($1{,}181{,}371$ stored parameters) runs $9{,}600$ AdamW (LR $10^{-4} \to 5\times 10^{-6}$) + $1{,}000$ L-BFGS steps with bilinear attention anchor weight $\lambda_{\rm prior}=0.02$ (anchor penalty $0.0 \to 3.095\times 10^{-4}$; sum of single- and multi-position endpoint losses $2.092\times 10^{-4}$; all three global L-BFGS phases executed to their step caps).

\paragraph{Algebraic Checks and Separate Synthetic Controls.}
Within the unified service, deterministic algebraic prechecks verified: (i)~40-round residual-bypass completion ($4.07\times 10^{-15}$ unregularized / $5.62\times 10^{-6}$ regularized across single-missing, split, and dual-defect matrix cases) and bilinear tensor conservation ($\le 4.22\times 10^{-16}$); (ii)~exact $0.0$ drift of the Stage-4 bilinear anchor under static $\mathrm{GL}(24)$, rotary $\mathbb{C}^\times$, and OV $\mathrm{GL}(32)$ gauge transforms (plus independence from the $40$ excluded attention-bias coordinates per head, $960$ total), with $12$-direction finite-difference gradient agreement $7.82\times 10^{-10}$.
Separate synthetic module-level controls were executed prior to the unified service (not re-executed inside the unified service), verifying $24/24$ unordered head recovery ($0.376\%$ median / $0.415\%$ max OV error, $1.146\%$ median / $1.473\%$ max 3-point probability error), $6/6$ causal ordering ($10.25\%$ leakage with $m=7$ knock-in), and $0.189\%$--$0.213\%$ finite-$R$ ($R=256$) observation-law truncation error.

\end{document}